\RequirePackage{luatex85}
\documentclass[a4paper,twocolumn,11pt,unpublished]{quantumarticle}
\pdfoutput=1
\usepackage[utf8]{inputenc}
\usepackage[english]{babel}
\usepackage[T1]{fontenc}
\usepackage{amsmath}
\usepackage{amssymb}
\usepackage{amsthm}
\theoremstyle{plain}
\newtheorem{theorem}{Theorem}
\newtheorem{proposition}{Proposition}

\newtheorem{corollary}{Corollary}

\theoremstyle{definition}
\newtheorem{definition}{Definition}
\theoremstyle{remark}

\newcommand{\W}[1]{W(2#1-1,2)}
\newcommand{\Pauli}{\mathcal{P}}
\newcommand{\wt}{\operatorname{wt}}
\usepackage{graphicx}
\usepackage{hyperref}
\usepackage{booktabs}

\usepackage{todonotes}

\usepackage[numbers]{natbib}

\title{Quantum advantage and its robustness to noise in doily-like nonlocal games}

\author{Andr\'as Bodor}
\affiliation{HUN-REN Wigner Research Centre for Physics, Budapest, Hungary}
\affiliation{Institute of Mathematics and Informatics, Faculty of Science,
University of P\'ecs, H-7624 P\'ecs, Ifj\'us\'ag \'utja 6, Hungary}
\orcid{0000-0002-0972-7252}
\author{G\'abor Homa}
\affiliation{HUN-REN Wigner Research Centre for Physics, Budapest, Hungary}
\orcid{0000-0001-9806-7358}
\author{P\'eter Naszvadi}
\affiliation{Faculty of Informatics, E\"otv\"os Lor\'and University, 1117 Budapest, Hungary}
\affiliation{HUN-REN Wigner Research Centre for Physics, Budapest, Hungary}
\orcid{0009-0000-6330-2397}
\author{M\'aty\'as Koniorczyk}
\affiliation{HUN-REN Wigner Research Centre for Physics, Budapest, Hungary}
\orcid{0000-0002-2710-493X}

\begin{document}

\maketitle

\begin{abstract}
  We consider a broad class of pseudo-telepathy games built on
  commuting Pauli observables, such as the magic square and doily
  games, from single small configurations to two families of games
  defined for any number of qubits. This serves as a basis for the
  study of the behavior of quantum advantage when using imperfect
  entangled resources. We bound the best classical winning probability
  from below for any number of qubits, and give an explicit classical
  strategy for the three-qubit game in which both players receive
  commuting triples. We also formulate the search for the best
  classical strategy as a mixed-integer linear program, whose solution
  comes with a certificate of optimality; for three qubits, it
  independently proves the known classical value. For imperfect
  entangled pairs in identical Werner states, we derive the quantum
  winning probability of every game in closed form, and determine the
  noise threshold of the advantage exactly wherever the classical
  value is known, up to four qubits. For larger numbers of qubits
  where the value is not known, the closed-form bounds still locate
  the critical fidelity within narrow bounds. No game on all
  observables of more qubits tolerates noticeably more noise than the
  doily, and the required quality of the pairs approaches perfection.
  For some games with equal winning probability, the imperfect
  entanglement introduces different quantum winning probabilities.
\end{abstract}

\section{Introduction}
\label{sec:introduction}

Contextuality and nonlocality are fundamental questions in quantum
mechanics. According to the Kochen--Specker
theorem~\cite{KochenSpecker1967,Bell1966rmp}, when measuring different
sets of commuting observables on a physical system, the results cannot
be explained with any assignment of fixed values of
observables. Hence, no noncontextual hidden variable models of quantum
measurements
exist. Bell-nonlocality~\cite{Bell1964,Clauser1969prl,Brunner2014rmp}
on the other hand addresses setups in which spatially separated
parties perform measurements on physical systems at their locations
(which can be entangled). The measurement results cannot be explained
with a model employing local assignments and pre-shared random
resources: no local hidden variable models are applicable. Bell-type
setups can be considered as Bayesian games that are played using a
nonlocal resource~\cite{Brunner2014rmp}, also termed `nonlocal
games'~\cite{Cleve2004ccc}.

Contextuality and nonlocality are related concepts. As an example,
consider the most commonly addressed contextuality scenario using
Pauli-observables on quantum bits, the Peres--Mermin magic
square~\cite{Peres1990pla,Mermin1990prl}. Here, nine two-qubit
observables form six commuting triples, and no assignment of $\pm1$
values reproduces all six operator products. The same proof can be
considered as a Bell-type scenario or nonlocal game: two players who
share Bell pairs win it with certainty, while classical players win it
only with probability $8/9$~\cite{Aravind2002fpl,Brassard2005fp}. This
conversion of a noncontextuality scenario to a Bell-type experiment
introduces a kind of device independence not present in contextuality:
Bell nonlocality can be characterized entirely with the nonlocal
nature of the experiment's behavior, regardless of how it is realized
physically.

In the study of contextuality, given a fixed number of qubits, an
important question is to find commuting sets of Pauli observables that
show contextuality, like those of Peres--Mermin magic square. We will
briefly review the current status of such generalizations in
Section~\ref{sec:opconstruct}. The $n$-qubit Pauli observables, up to
sign, correspond to the points of the symplectic polar space $W_{n}$,
and commuting triples whose product is $\pm I$ to its
lines~\cite{Saniga2007astp,Saniga2007sigma}, where $I$ denotes the
identity operator. This correspondence makes the tools of finite
geometry available for the study of contextuality. Every set of lines,
together with the signs of the operator products, is a candidate proof
of contextuality. Its \emph{contextuality degree}, the least number of
lines that every noncontextual assignment
violates~\cite{deBoutray2022jpa}, fixes both the noncontextual bound
of the associated Cabello-type inequality and the classical value of
the associated line--point
games~\cite{Arkhipov2012,Kelleher2024jpa}. It is known exactly for the
doily ($3$), for the three-qubit quadrics ($21$ and
$9$)~\cite{deBoutray2022jpa}, for the whole three-qubit space
($63$)~\cite{Muller2024mscs,Saniga2025quantum}, and, very recently,
for the four-qubit hyperbolic quadric ($315$)~\cite{Li2026arxiv}. For
all these configurations at least a fifth of the lines must be
violated~\cite{Muller2025jpa,Li2026arxiv}, whereas for the magic
square, the two-qubit hyperbolic quadric, it is one line out of six.
(The concept of quadrics will be defined precisely later.)

Under ideal circumstances, that is, using perfect maximally entangled
states and perfect measurement devices, the winning probability of such nonlocal games is 1 (hence
they are also termed `pseudo-telepathy games'). In physical
realizations, however, it is important to address the question of
robustness against imperfections of the entangled resource.
In
a previous study~\cite{Homa2026jpa} we determined for the magic square
and the doily, how much noise the quantum advantage tolerates.

\section{Contributions}
\label{sec:contributions}

Studies of Pauli-based pseudo-telepathy games, such as the
Mermin--Peres magic square game and the doily and eloily games, often
focus on small configurations of commuting observables of two or three
qubits. Here we consider two families of games, a line--point and a
line--line version, on the configuration of all commuting triples of
$n$-qubit Pauli observables and on its quadrics, for every $n$; these
contain the known games as special cases: for two qubits, the
line--line version is the doily game on the whole space and the magic
square game on its hyperbolic quadrics.

So far, the best classical winning probability of such games has been
computed case by case, with dedicated proofs or SAT-solver searches,
and only up to four qubits; for the games on all $n$-qubit
observables, we bound it from below in closed form for every $n$. For
the line--line version on all three-qubit observables, whose classical
value is not known, we give an explicit classical strategy that
concentrates all its losses on a few observables and wins with
probability $31/35$.

We formulate the computation of the best classical strategy of the
line--point version (or, equivalently, the contextuality degree of the
configuration) as a compact mixed-integer linear program. This can be
handled with standard solvers and applies to any configuration of the
discussed kind. Besides the best strategy found, the solver provides a
dual bound: a certified upper bound on the classical winning
probability, which remains valid even if the run is stopped before
achieving a proven optimum. We validate the method on all cases with a
known classical value up to three qubits, where the two bounds meet.
For all three-qubit observables, this gives a computer-assisted proof
of the classical value that is independent of the earlier ones,
including a SAT-solver search.

The results described so far, which bound the classical value that any
quantum strategy has to beat, enable us to investigate the robustness
of the games in question against imperfections of the entangled
resource when played with the standard quantum strategy. In this
strategy both parties use perfect projective measurements on their
quantum bits, and always win if they share pairs of perfect Bell states as
entangled resource. Here we consider all qubit pairs to be in
identical Werner states (that is, Bell states mixed with white noise)
as the particular model for the imperfection.
This generalizes our earlier analysis of the magic square and the doily
games~\cite{Homa2026jpa} to both families of games, for any number of
qubits.

We show that, for both versions of the games, on all $n$-qubit
observables and on every quadric, the quantum winning probability
depends only on how many of the observables act nontrivially on how
many qubits, and we give it in closed form for every $n$. On all
$n$-qubit observables as well as on their quadrics, it is governed by
the fidelity of the whole shared state.

From this we obtain the critical fidelity of the qubit pairs above
which the quantum players beat every classical strategy. Where the
classical value is known, we determine it exactly; in the line--point
version it is $0.935$ for the doily and $0.954$ for all three-qubit
observables.  Configurations with the same classical value, even ones
related by a Clifford transformation~\cite{Gottesman1998group22}, turn out to have different
critical fidelities: the noise, acting on each qubit pair separately,
results in different quantum winning probabilities for certain games
whose classical winning probabilities equal.  

Where the classical value is not known, closed-form bounds still locate
the critical fidelity of the line--point version on all $n$-qubit
observables to within $0.034$ for every $n$, so they are informative
already for the small numbers of qubits that experiments can reach. The
critical fidelity tends to one as $n$ grows, and with the standard
strategy, no such game on three or more qubits tolerates noticeably
more noise than the doily.

The results have implications from an experimental perspective,
too. The closed-form bounds tell how good the qubit pairs have to be:
below the lower one, the standard strategy cannot show a quantum
advantage, while above the upper one it certainly does, even where the
exact classical value is unknown. Among configurations with the same
classical value, one can choose the one most robust to the noise of
the available source. With the independently noisy pairs, playing
these games on more qubits makes the advantage harder, not easier, to
observe.

\section{Background}
\label{sec:background}

Here we first summarize briefly the mathematical methods for the study
of contextuality scenarios and games corresponding to them,
introducing the key concepts and the literature background. Then we
describe the considered quantum states.

\subsection{Contextual constructions and nonlocal games}
\label{sec:opconstruct}

To introduce the mathematical framework, we first define the operators
describing the considered observables.
\begin{definition}[Pauli words]
  An $n$-qubit Pauli word is a tensor product
  $P=\sigma_1\otimes\cdots\otimes\sigma_n$,
  $\sigma_j\in\{I,X,Y,Z\}$, $j=1,\ldots,n$, where $I$ is the identity, and $X,\ Y,\ Z$
  denote the Pauli operators. Pauli words are Hermitian, and they
  carry no phase factor: $-P$ and $\pm iP$ are not Pauli words. There
  are $4^n$ Pauli words, and $\Pauli_n$ denotes the set of the $4^n-1$
  words different from $I^{\otimes n}$. Let $\eta_j(P)=\sigma_j$
  denote the $j$-th factor of the word $P$. For example
  $\eta_3(I \otimes X \otimes Y \otimes Z)=Y$.  Usually we omit the
  tensor product operators and write $IXYZ$ instead of
  $I \otimes X \otimes Y \otimes Z$.
\end{definition}

\begin{definition}[Symplectic encoding]
  Consider the following mapping of single-qubit operators onto $GF(2)^2$:
  \begin{eqnarray*}
    I\mapsto(0,0), \\
    X\mapsto(1,0), \\
    Z\mapsto(0,1),\\
    Y\mapsto(1,1).
  \end{eqnarray*}
  Applying it factorwise, $\sigma_j\mapsto(a_j,b_j)$, gives a
  bijection $P\mapsto x_P=(a_1,b_1,\dots,a_n,b_n)$ from the $4^n$
  Pauli words onto $GF(2)^{2n}$.  The identity word is mapped to
  $0$. The multiplication of words corresponds to the addition in
  $GF(2)^{2n}$: for all Pauli words $P,Q,R$,
  \begin{equation}
    PQ \propto R\iff x_P+x_Q=x_R,\label{eq:pauligfmult},
  \end{equation}
  where ``$\propto$'' denotes equality up to a complex phase factor in
  $\{\pm 1,\pm i\}$.
\end{definition}

\begin{definition}[Symplectic form]
  \label{def:symplectic}
We use the symplectic form 
  \begin{equation}
    \langle x_P,x_Q\rangle=\sum_{j=1}^n(a_jb'_j+b_ja'_j)\bmod 2,\label{eq:symplecticform}
  \end{equation}
  where $a_j,b_j$, and $a'_j,b'_j$ are the components of $x_P$ and
  $x_Q$, respectively.  This is a nondegenerate alternating bilinear
  form on $GF(2)^{2n}$.
\end{definition}
Importantly, two Pauli words $P$ and $Q$ commute iff
$\langle x_P,x_Q\rangle=0$~\cite{Saniga2007astp}.

\begin{definition}[Totally isotropic subspace]
A subspace $U\le GF(2)^{2n}$ with $\langle u,v\rangle=0$ for all
$u,v\in U$.
\end{definition}
Here a comment on the use of the word ``dimension'' is in
order. Throughout this paper, dimension means the dimension of a
linear subspace of $GF(2)^{2n}$; a $k$-dimensional subspace has $2^k$
elements. Since a totally isotropic subspace $U$ is contained in its
orthogonal complement with respect to $\langle\cdot,\cdot\rangle$,
whose dimension is $2n-\dim U$, we have
$\dim U\le n$. The finite-geometry
literature~\cite{Saniga2007astp,deBoutray2022jpa,Muller2024mscs} uses
the projective dimension $k-1$ instead, regarding the $1$-dimensional
subspaces of $GF(2)^{2n}$ as the points of the projective space
$PG(2n-1,2)$.

\begin{definition}[Symplectic polar space $\W{n}$]
  The symplectic polar space $\W{n}$ is the set of the nonzero
  totally isotropic subspaces of $(GF(2)^{2n},\langle\cdot,\cdot\rangle)$,
  two of them being \emph{incidental} if one contains the
  other~\cite{Saniga2007astp,deBoutray2022jpa}. Its elements of
  dimension $1$, $2$, and $n$ are called \emph{points},
  \emph{lines}, and \emph{generators}, respectively.
\end{definition}
Over $GF(2)$, the subspace spanned by a nonzero vector $x$ is
$\{0,x\}$, and the subspace spanned by two distinct nonzero vectors
$x,y$ is $\{0,x,y,x+y\}$. As $\langle\cdot,\cdot\rangle$ is
alternating, every $1$-dimensional subspace of $GF(2)^{2n}$ is totally
isotropic. Hence the points of $\W{n}$ are all the $4^n-1$ subspaces
$\{0,x\}$, $x\neq0$, and can be identified with the nonzero vectors
$x$. A $2$-dimensional subspace $\{0,x,y,x+y\}$ is totally isotropic
iff $\langle x,y\rangle=0$; such a line contains the three points $x$,
$y$, $x+y$. $\W{n}$ has
$4^n-1$ points, $(4^n-1)(4^{n-1}-1)/3$ lines, and every point lies on $4^{n-1}-1$ of
them. The notation $W(2n-1,2)$ refers to the dimension $2n-1$ of the
projective space $PG(2n-1,2)$ and to the order $2$ of the field; the
same space is also denoted by $W_{2n-1}(2)$~\cite{Saniga2007astp} and
by $W_n$~\cite{deBoutray2022jpa,Muller2024mscs}, and it is called the
symplectic polar space of rank $n$.

Let us discuss the relation of Pauli words and $\W{n}$. The symplectic
encoding translates $\W{n}$ into the language of
observables~\cite{Saniga2007astp}. By Eq.~\eqref{eq:pauligfmult} and
the commutation criterion, totally isotropic subspaces are in
one-to-one correspondence with the nonempty sets of pairwise commuting Pauli words that
are closed under multiplication up to a sign (the product of commuting
Hermitian words is Hermitian, so the phase is $\pm1$); a
$k$-dimensional one corresponds to $2^k$ words including
$I^{\otimes n}$. In particular, the points of $\W{n}$ correspond to
the words $P\in\Pauli_n$; the lines to the sets
$\{P,Q,R\}\subset\Pauli_n$ of pairwise commuting words with
$PQR=\pm I^{\otimes n}$, i.e., to contexts of three commuting
observables; and the generators to the maximal sets of $2^n-1$
pairwise commuting words of $\Pauli_n$.

Incidence corresponds to the inclusion of these sets, and two distinct
points lie on a common line iff the corresponding words commute. For $n=2$
this gives the $15$ points and $15$ lines of the
doily~\cite{Polster2001mi}, for $n=3$ the $63$ points and $315$
lines.

For the rest of the paper we fix the labelling that assigns
to each point $\{0,x\}$ of $\W{n}$ the unique Pauli word
$P\in\Pauli_n$ with $x_P=x$. We call the point labelled by $P$ simply
the point $P$, and the line whose points are labelled by $P$, $Q$, $R$
the line $\{P,Q,R\}$. Points and lines are always meant in this sense
in the presentation of our results. The Pauli words,
however, carry more information than the points: being concrete
operators, they determine the sign of each line
(Definition~\ref{def:sign}), which
is not a property of $\W{n}$ itself.

Besides the whole symplectic polar space $\W{n}$, its subgeometries
are also interesting from the point of view of
contextuality. Therefore we need the following definitions.  As we are
only interested in the zeros of quadratic forms, it is enough to
define quadratic forms in their polar form.
\begin{definition}[Quadratic forms]
  A \emph{quadratic form} (in polar form) is a map
  $q:GF(2)^{2n}\to GF(2)$ with $q(x+y)=q(x)+q(y)+\langle x,y\rangle$
  for all $x,y\in GF(2)^{2n}$. For $x=(a_1,b_1,\dots,a_n,b_n)$ let
  $q_0(x)=\sum_{j=1}^na_jb_j$. The quadratic forms with polar form
  $\langle\cdot,\cdot\rangle$ are exactly the maps
  $q_s(x)=q_0(x)+\langle s,x\rangle$, $s\in GF(2)^{2n}$; the vector
  $s$ is called the \emph{seed} of $q_s$.
\end{definition}

\begin{definition}[Quadric]
  The \emph{quadric} $\mathcal{Q}_s$ consists of the points $\{0,x\}$ of
  $\W{n}$ with $q_s(x)=0$, and of the lines of $\W{n}$ all of whose
  points belong to $\mathcal{Q}_s$.
\end{definition}

\begin{definition}[Hyperbolic / elliptic quadric]
  The quadric $\mathcal{Q}_s$ is \emph{hyperbolic} if $q_0(s)=0$ and
  \emph{elliptic} if $q_0(s)=1$. A hyperbolic quadric has
  $(2^n-1)(2^{n-1}+1)$, an elliptic one $(2^n+1)(2^{n-1}-1)$ points.
\end{definition}
In the language of Pauli words, $q_0(x_P)$ is the parity of the number
of $Y$ factors of $P$, and $\langle x_S,x_P\rangle=0$ iff $P$ commutes
with $S$. Labelling the seed by the Pauli word $S$ with $x_S=s$, and
writing $\mathcal{Q}_S$ for $\mathcal{Q}_s$, the points of $\mathcal{Q}_S$ are therefore the words
that commute with $S$ and contain an even number of $Y$'s, or
anticommute with $S$ and contain an odd number of $Y$'s; $\mathcal{Q}_S$ is
hyperbolic if $S$ contains an even number of $Y$'s, and elliptic
otherwise.

\begin{definition}[Sign of a line]
  \label{def:sign}
  Let $\ell$ be a line of $\W{n}$, and let $P,Q,R\in\Pauli_n$ be the
  labels of its three points. The \emph{sign} $\epsilon(\ell)\in\{\pm1\}$
  of $\ell$ is defined by $PQR=\epsilon(\ell)\,I^{\otimes n}$. The line
  $\ell$ is \emph{positive} if $\epsilon(\ell)=+1$ and \emph{negative} if
  $\epsilon(\ell)=-1$; for a set $L$ of lines, $L^+$ and $L^-$ denote its
  positive and negative lines.
\end{definition}
The sign is well defined: $P$, $Q$, $R$ commute pairwise, so their
product does not depend on the order of the factors, and it is a
Hermitian multiple of $I^{\otimes n}$ by Eq.~\eqref{eq:pauligfmult},
i.e., it is $\pm I^{\otimes n}$. Unlike the line itself, the sign depends on
the labelling: labelling a point by $-P$ instead of $P$ would flip the
signs of all lines through it.

\begin{definition}[Configuration]
  A \emph{configuration} is a triple $\mathcal C=(V,L,\epsilon)$, where
  $V$ is a set of points of $\W{n}$, $L$ is a set of lines of $\W{n}$
  all of whose points belong to $V$, and $\epsilon:L\to\{\pm1\}$ is the
  sign of Definition~\ref{def:sign} restricted to $L$.
\end{definition}
In this paper, $V$ and $L$ are the points and lines of $\W{n}$ or of one
of its quadrics.

\begin{definition}[Noncontextual assignment, contextuality degree]
  A \emph{noncontextual assignment} on a configuration
  $\mathcal C=(V,L,\epsilon)$ is a map $f:V\to\{\pm1\}$. It
  \emph{satisfies} a line $\ell$ if $\prod_{P\in\ell}f(P)=\epsilon(\ell)$,
  and \emph{violates} it otherwise. $\mathcal C$ is \emph{contextual}
  if no assignment satisfies all of its lines, and its
  \emph{contextuality degree} $d(\mathcal C)$ is the minimal number of
  lines violated by an assignment~\cite{deBoutray2022jpa}.
\end{definition}
Physically, $f$ assigns a predetermined outcome to each observable,
independently of the context (i.e., the other observables) in which it
is measured, whereas quantum mechanics requires the product of the
outcomes of the three commuting observables of a line to be
$\epsilon(\ell)$.

Known contextual configurations include the following.
\begin{itemize}
\item The two-qubit hyperbolic quadric $Q_{I\otimes I}$, consisting of
  the words with an even number of $Y$'s, is the Peres--Mermin magic
  square~\cite{Peres1990pla,Mermin1990prl}: $9$ points and $6$ lines,
  exactly one of which, $\{XX,YY,ZZ\}$, is negative. Every point lies
  on two lines, so $\prod_{\ell\in L}\prod_{P\in\ell}f(P)=+1$ for every
  $f$, whereas $\prod_{\ell\in L}\epsilon(\ell)=-1$. Hence no assignment
  satisfies all lines, and $d=1$.
\item The doily $W(3,2)$: $15$ points, $15$ lines,
  $d=3$~\cite{deBoutray2022jpa}.
\item The three-qubit quadrics: every hyperbolic one ($35$ points,
  $105$ lines) has $d=21$, and every elliptic one, the eloily
  ($27$ points, $45$ lines), has $d=9$~\cite{deBoutray2022jpa,Kelleher2024jpa}.
\item The three-qubit space $W(5,2)$: $63$ points, $315$ lines,
  $d=63$~\cite{Muller2024mscs,Saniga2025quantum}.
\item The four-qubit hyperbolic quadrics: $135$ points, $1575$ lines,
  and, as recently shown, $d=315$~\cite{Li2026arxiv}.
\end{itemize}
The contextuality degree of a quadric depends only on its type. A
Clifford unitary maps every Pauli word to a Pauli word up to a sign,
and acts on $\W{n}$ as a symplectic
map~\cite{Gottesman1998group22,Calderbank1998ieee,Dehaene2003pra}; it changes the signs of the
lines only by flipping the signs of all lines through some points,
which is compensated by changing the sign of the assignment $f$ at
these points. The symplectic maps act transitively on the hyperbolic
and on the elliptic quadrics, so all quadrics of the same type have the
same contextuality degree.

Having discussed the construction of noncontextual assignments and
contextual configurations, let us turn our attention to the nonlocal
game aspect of these.
\begin{definition}[Nonlocal game]
  A two-player nonlocal game $G$ is given by finite question sets $X$
  and $Y$, answer sets $A_x$ ($x\in X$) and $B_y$ ($y\in Y$), a
  probability distribution $\pi$ on $X\times Y$, and a winning
  predicate $V(a,b\,|\,x,y)\in\{0,1\}$. A referee draws $(x,y)$
  according to $\pi$ and sends $x$ to Alice and $y$ to Bob, who answer
  $a\in A_x$ and $b\in B_y$ without communicating; they win iff
  $V(a,b\,|\,x,y)=1$~\cite{Brassard2005fp,Arkhipov2012}.
\end{definition}

\begin{definition}[Classical value]
  A \emph{deterministic classical strategy} for $G$ is a pair of maps
  $x\mapsto a(x)\in A_x$ and $y\mapsto b(y)\in B_y$. Its winning
  probability is
  \begin{equation}
    p(a,b)=\sum_{x\in X,\,y\in Y}\pi(x,y)\,V\bigl(a(x),b(y)\,|\,x,y\bigr).
  \end{equation}
  The \emph{classical value} of $G$ is $\omega(G)=\max_{a,b}p(a,b)$,
  and $1-\omega(G)$ is its \emph{classical loss}.
\end{definition}
A classical strategy using shared randomness is a probability mixture
of deterministic strategies; its winning probability is an average of
values $p(a,b)$, hence it cannot exceed $\omega(G)$~\cite{Arkhipov2012}.

In the present contribution we consider the following two types of games.

\begin{definition}[Line--point game $G_{L-P}(\mathcal C)$]
  \label{def:lpg}
  Let $\mathcal C=(V,L,\epsilon)$ be a configuration. In the game
  $G_{L-P}(\mathcal C)$, $X=L$, $Y=V$, and $\pi(\ell,P)=1/(3|L|)$ if
  $P\in\ell$ and $0$ otherwise, i.e., the referee draws a line $\ell$
  uniformly and a point $P$ of it uniformly. Alice answers a map
  $a_\ell:\ell\to\{\pm1\}$, Bob answers $b\in\{\pm1\}$. They win iff
  $\prod_{Q\in\ell}a_\ell(Q)=\epsilon(\ell)$ and $a_\ell(P)=b$. We write
  $\omega_{L-P}(\mathcal C)=\omega(G_{L-P}(\mathcal C))$.
\end{definition}
Alice assigns values to the points of $\ell$, not to positions in an
ordered triple, so she does not learn which point Bob received.
$G_{L-P}(\mathcal C)$ is the binary constraint system game of the
configuration, with the lines as constraints and the points as
variables~\cite{Cleve2014icalp,Arkhipov2012}.

\begin{definition}[Line--line game $G_{L-L}(\mathcal C)$]
  \label{def:llg}
  Let $\mathcal C=(V,L,\epsilon)$ be a configuration in which every
  point lies on at least two lines, and let $r_P$ denote the number of
  lines of $L$ through the point $P$. In the game $G_{L-L}(\mathcal C)$,
  $X=Y=L$, and $\pi(\ell_A,\ell_B)=1/\bigl(|V|\,r_P(r_P-1)\bigr)$ if
  $\ell_A\neq\ell_B$ meet in the point $P$, and $0$ otherwise, i.e.,
  the referee draws a point $P$ uniformly and an ordered pair of
  distinct lines through $P$ uniformly, without announcing $P$. Alice
  answers a map $a:\ell_A\to\{\pm1\}$, Bob a map $b:\ell_B\to\{\pm1\}$.
  They win iff $\prod_{Q\in\ell_A}a(Q)=\epsilon(\ell_A)$,
  $\prod_{Q\in\ell_B}b(Q)=\epsilon(\ell_B)$, and
  $a(P)=b(P)$~\cite{Kelleher2024jpa}. We write
  $\omega_{L-L}(\mathcal C)=\omega(G_{L-L}(\mathcal C))$.
\end{definition}
Two distinct lines of $\W{n}$ meet in at most one point, so $P$ is
determined by $(\ell_A,\ell_B)$. On the magic square every point lies
on one row and one column, so $G_{L-L}$ is the magic square game, in which
one player receives a row and the other a column; its classical value
is $8/9$~\cite{Aravind2002fpl,Brassard2005fp}. On the doily, $G_{L-L}$ is
the doily game of~\cite{Kelleher2024jpa}, with classical value $13/15$.
Kelleher et al.\ define this game on the magic square, the doily, and
the eloily~\cite{Kelleher2024jpa}; $G_{L-L}(\mathcal C)$ generalizes it to
an arbitrary configuration.

The classical value of the line--point game is determined by the
contextuality degree: \emph{for every configuration
$\mathcal C=(V,L,\epsilon)$,
$\omega_{L-P}(\mathcal C)=1-d(\mathcal C)/(3|L|)$.} Indeed, fix Bob's
answers, i.e., an assignment $f:V\to\{\pm1\}$. If $f$ satisfies a line
$\ell$, Alice answers $a_\ell=f|_\ell$, and they win for every
$P\in\ell$. If $f$ violates $\ell$, every answer $a_\ell$ respecting
the sign of $\ell$ differs from $f$ in at least one point of $\ell$,
and changing $f$ in exactly one point gives such an answer; thus, given
$\ell$, they lose with probability $1/3$. Hence the best winning
probability with Bob's answers $f$ is
$1-\#\{\ell\in L:\ f\text{ violates }\ell\}/(3|L|)$, and maximizing over
$f$ gives the claim. For example, $\omega_{L-P}=17/18$ for the
magic square and $\omega_{L-P}=14/15$ for the doily. The constant
assignment $f\equiv+1$ violates exactly the negative lines, so
$d(\mathcal C)\le|L^-|$ and $\omega_{L-P}(\mathcal C)\ge1-|L^-|/(3|L|)$.

\subsection{Werner-state quantum resource model}
\label{sec:methods-werner}

Entangled resources are not perfect in reality. Their actual quantum
state depends on the circumstances~\cite{Hanyecz2025cryptography}. The imperfect
counterpart of qubit Bell-states is typically modeled with a Werner
state. Werner states are parametrized by a single fidelity $0\le F\le1$
relative to a Bell state, and they are mixtures of the Bell-state and
the completely mixed state. We write them as
\begin{equation}
  \rho_F=F\,|\Phi^+\rangle\langle\Phi^+|
  +\lambda\bigl(I\otimes I-|\Phi^+\rangle\langle\Phi^+|\bigr).
  \label{eq:werner}
\end{equation}
with $\lambda=(1-F)/3$.  Our perfect Bell state is
$|\Phi^+\rangle=(|00\rangle+|11\rangle)/\sqrt2$, which has probability
$F$, and each of the three wrong Bell states has probability
$\lambda$, $F+3\lambda=1$.  The state in~\eqref{eq:werner} is
local-unitarily equivalent to the states introduced by
Werner~\cite{Werner1989pra}. It is entangled iff
$F>1/2$~\cite{HorodeckiMPR1996pla}, and for $F=1/4$ is the completely
mixed state.

Consider now a game in which two players share $n$ identical pairs of
entangled qubits.  The state of the shared entangled resource is thus
$\rho_F^{\otimes n}$, Alice holding the first and Bob the second qubit
of each pair. The fidelity of the whole shared state with
$|\Phi^+\rangle^{\otimes n}$ is $F^n$.

In this paper we assume that while the entangled resource can be
imperfect, the parties carry out perfect projective measurements on
their qubits.  For a Pauli word $P$ let $P^T$ denote its transpose in
the computational basis; $P^T=\pm P$, with the sign $-1$ iff $P$
contains an odd number of $Y$'s. With the state
$|\Phi^+\rangle^{\otimes n}$, measuring $P$ on Alice's and $P^T$ on
Bob's qubits gives perfectly correlated results.  With Werner states,
consider first a single qubit pair and a Pauli operator
$\sigma\in\{X,Y,Z\}$. The outcomes of $\sigma$ and $\sigma^T$ agree
for the correct Bell state and for one of the wrong ones, and disagree
for the other two; hence they agree (``good'' outcome) with
probability
\begin{equation}
  F+\lambda=\frac{1+2F}{3}
  \label{eq:jo}
\end{equation}
and disagree (``bad'' outcome) with probability
\begin{equation}
  2\lambda=\frac{2-2F}{3}.
  \label{eq:rossz}
\end{equation} For a Pauli word, the identity factors do not
contribute, and the product of the outcomes on the pairs agrees iff
there is an even number of bad outcomes among the non-identity
positions. Writing $\wt(P)$ for the \emph{weight} of $P$, i.e., the
number of its non-identity tensor factors, the outcomes of $P$ and
$P^T$ therefore agree with probability
\begin{equation}
  \pi_k=\sum_{j=0}^{\lfloor k/2\rfloor}\binom{k}{2j}\,(2\lambda)^{2j}\,
  (F+\lambda)^{k-2j},
  \label{eq:pik}
\end{equation}
where $k=\wt(P)$.

\section{Problem description}
\label{sec:problem-description}

Existing doily-based pseudo-telepathy games (the Mermin--Peres magic
square, the doily, and the eloily games) are each built on a small
configuration of points and lines of $\W{n}$: the magic square is a
hyperbolic quadric of $W(3,2)$, the doily is the whole $W(3,2)$, and
the eloily is an elliptic quadric of $W(5,2)$~\cite{Kelleher2024jpa}.
Here we study the games of Section~\ref{sec:opconstruct} on the whole
space $\W{n}$ and on its quadrics, for any number $n$ of qubits.

Throughout this paper we consider two types of doily-like games: the
line-point games $G_{L-P}(\mathcal{C})$ (cf.\ Definition~\ref{def:lpg}),
and the line-line games $G_{L-L}(\mathcal{C})$
(cf.\ Definition~\ref{def:llg}).  In what follows, the set of points and
lines in $\mathcal{C}$ will either be all the points and lines of
$\W{n}$, or those of a quadric. We will use $G_{L-P}(n)$ and
$G_{L-L}(n)$ as a shorthand for these; the underlying geometry will be
clear from the context. Our main intention will be to study the
dependence on $n$ of certain quantities.

The doily game of~\cite{Kelleher2024jpa} is $G_{L-L}(2)$ on the whole
space, whereas $G_{L-P}(2)$ is its line-point variant.  The same games
played on a quadric are called hyperbolic and elliptic doily games;
for $n=2$ the hyperbolic doily game is the magic square game.

In all these configurations, every point lies on the same number $r$
of lines: $r=4^{n-1}-1$ in $\W{n}$, $r=2$ in the magic square, and
$r=9$ and $r=5$ in the hyperbolic and elliptic quadrics of $W(5,2)$,
respectively.  Consequently, in both games the point at which the
answers of the two players are compared, i.e., the common point of
their questions, is uniformly distributed on the points of the
configuration: in the line-line game by definition, and in the
line-point game because the pair $(\ell,P)$ is uniform on the
$3|L|=r|V|$ incidental pairs.

We write $S_{\text{cl}}$ for the classical winning probability (the
classical value) of a game. This will be compared with $S_Q$, the
winning probability attained with the following quantum strategy.

Assume that the players share $n$ pairs of quantum bits in the
maximally entangled state $|\Phi^+\rangle^{\otimes n}$.  The players
can win all these games with certainty by the standard
strategy~\cite{Aravind2002fpl,Brassard2005fp,Kelleher2024jpa}: a
player who receives a line $\{P,Q,R\}$ measures the three commuting
observables jointly on her or his $n$ qubits, Alice measuring $P,Q,R$
and Bob $P^T,Q^T,R^T$; a player who receives a point $P$ measures $P$
(Alice) or $P^T$ (Bob). The answers are the measured eigenvalues. We
use the same strategy with the state $\rho_F^{\otimes n}$.

With nonmaximally entangled quantum resources, the players cannot win
the game with certainty.  Executing the same protocol with such
resources, the quantum strategy beats every classical strategy iff
$S_Q>S_{\text{cl}}$. Assuming qubits, each in a Werner state of
Eq.~\eqref{eq:werner}, one can ask for the critical fidelity at which
this happens, how it depends on $n$, and how accurately it can be
determined when the classical value is not known exactly. This is the
main question of the present contribution.  It requires the study of
multiple aspects. The bounds on the classical value (i.e., on the
contextuality degree) is addressed in Sections~\ref{sec:methods-milp}
and~\ref{sec:results-classical}). The quantum winning probability is
studied in Section~\ref{sec:results-quantum}.

\section{Results}
\label{sec:results}

Having presented the scientific context, now let us describe our results in detail.

\subsection{Classical-bound computation via 0-1 LP / MILP relaxation}
\label{sec:methods-milp}

By Section~\ref{sec:opconstruct}, the classical winning probability of
the line--point game is $1-d(\mathcal C)/(3|L|)$, so it is governed by
the minimal number of lines violated by a noncontextual assignment $f$.
Writing $f(i)=(-1)^{x_i}$ with $x_i\in\{0,1\}$ for each point $i$, a
line $\{i,j,k\}$ is satisfied iff $x_i+x_j+x_k$ is even for a positive
and odd for a negative line. Finding an optimal assignment thus means
finding the largest number of simultaneously satisfiable equations in
a system of linear equations over $GF(2)$ with three variables in each
equation, an instance of the MAX-3LIN problem; for general such
systems, even approximating the optimum is
NP-hard~\cite{Hastad2001jacm}, and brute force is hopeless already for
$n=3$, where there are $2^{63}$ assignments. Starting from this
observation, we formulate the problem as a compact 0-1 linear program
that off-the-shelf mixed-integer linear programming (MILP) solvers can
handle. A MILP solver also returns a provable lower bound on the
optimum during its search, even if it does not terminate, which can be
useful for $n\ge4$.

To build up -- and then solve -- a tailored MILP model is a way to find
an optimal noncontextual assignment with the least number of violated
lines. The sets, parameters and variables of the model are listed in
Table~\ref{tab:milp}.

\begin{table}[htbp]
  \centering
  \caption{Input sets, parameters, and variables of the MILP models.}
  \label{tab:milp}
  \begin{tabular}{@{}ll@{}}
    \toprule
    \multicolumn{2}{@{}l}{Sets}\\
    \midrule
    $V$ & set of points \\
    $L$ & set of lines \\
    $L^-$, $L^+$ & sets of negative and positive lines \\
    \midrule
    \multicolumn{2}{@{}l}{Parameter}\\
    \midrule
    $n$ & number of qubits, $\W{n}$ \\
    \midrule
    \multicolumn{2}{@{}l}{Variables}\\
    \midrule
    $x_i$ & binary; $f(i)=-1$ iff $x_i=1$, $i\in V$ \\
    $s_{i,j,k}$ & indicator of the violated line $\{i,j,k\}$ \\
    $d_{i,j,k}$ & integer helper variable for the parity \\
    \bottomrule
  \end{tabular}
\end{table}

The following integer linear program models finding an optimal
noncontextual assignment. A line is satisfied iff it contains an even
number of points with $f=-1$ and is positive, or an odd number and is
negative. The objective is to minimize the number of violated lines,
and the helper variables $d_{i,j,k}$ turn each constraint into an
equality modulo $2$:
\begin{align}
  \min\ & \sum_{\{i,j,k\}\in L}s_{i,j,k} \nonumber\\
  \text{s.t.}\ & x_i+x_j+x_k+2d_{i,j,k}-s_{i,j,k}=b_{i,j,k},
     \label{eq:milp1}\\
  & x_i,\,s_{i,j,k}\in\{0,1\},\quad d_{i,j,k}\in\mathbb Z, \nonumber
\end{align}
with one constraint for each line $\{i,j,k\}\in L$, where $b_{i,j,k}=1$ if
$\{i,j,k\}\in L^-$ and $b_{i,j,k}=0$ otherwise. Indeed, the constraint
expresses that $s_{i,j,k}\equiv x_i+x_j+x_k+b_{i,j,k}\pmod 2$, i.e.,
$s_{i,j,k}=1$ iff the line is violated.

An equivalent MILP is better suited for state-of-the-art solvers. Each
equality constraint contains exactly one $s$ variable, and if every
other variable and constant term is an integer, the constraint enforces
the integrality of $s$ as well. Relaxing the $s$ variables to the
convex domain $[0,1]$ therefore keeps the model equivalent to the
original one. Moreover, after changing the signs on the left-hand side
of the constraints, the integer variables $d_{i,j,k}$ can be restricted
to $\{0,1\}$:
\begin{align}
  \min\ & \sum_{\{i,j,k\}\in L}s_{i,j,k} \nonumber\\
  \text{s.t.}\ & x_i+x_j+x_k-2d_{i,j,k}-s_{i,j,k}=0, \nonumber\\
  &\hspace{8em}\{i,j,k\}\in L^+, \nonumber\\
  & x_i+x_j+x_k-2d_{i,j,k}+s_{i,j,k}=1, \nonumber\\
  &\hspace{8em}\{i,j,k\}\in L^-, \label{eq:milp2}\\
  & x_i,\,d_{i,j,k}\in\{0,1\},\quad 0\le s_{i,j,k}\le1. \nonumber
\end{align}
For every $x$, suitable values $d_{i,j,k}\in\{0,1\}$ exist (the sum
$x_i+x_j+x_k$ is between $0$ and $3$), so the optimum of
Eq.~\eqref{eq:milp2} is the contextuality degree. The number of integer
variables is $|V|+|L|$.

A generator script writes the model~\eqref{eq:milp2} in the CPLEX LP
format for the whole space $\W{n}$, for the hyperbolic quadric
$\mathcal Q_{I\cdots I}$, and for the elliptic quadric
$\mathcal Q_{YI\cdots I}$, for any $n$. The scripts, the models, the
solver outputs, and an independent check of the solutions are
available in the research data accompanying this paper (see the Data
availability statement). We solved the models with the solver SCIP
10.0.3 of the SCIP Optimization Suite~\cite{Hojny2025scip}, using the LP solver
SoPlex 9.0.0. We used default parameters, which include the PaPILO presolver and SCIP's
symmetry handling, and the random seed $42$. All runs were made on a
Linux host of the Wigner Scientific Computing Laboratory (WSCLAB) with two
AMD EPYC 7513 32-core processors ($64$ threads each) and $512$\,GB of RAM.
The branch-and-bound search ran on a single thread.
The results are summarized in Table~\ref{tab:milp-results}.

\begin{table}[htbp]
  \centering
  \caption{MILP results for the contextuality degree $d$. $|L^-|$,
    the number of negative lines, is the number of lines violated by
    the constant assignment $f\equiv+1$, and thus an upper bound on
    $d$. ``MILP'' gives the certified lower bound (the rounded-up dual
    bound of the solver) and the best value found (the primal bound);
    ``$=$'' means that the run proved optimality. ``Known'' is the value
    or the range from the literature: the lower bound $\lceil|L|/5\rceil$
    is from~\cite[Theorem~17]{Li2026arxiv}, the upper bound $315$ is the
    heuristic value of~\cite{Muller2025jpa}. The
    doily is $W(3,2)$, the magic square its hyperbolic quadric, and the
    eloily the elliptic quadric of $W(5,2)$; the other rows are $W(5,2)$
    and the hyperbolic (hyp.) and elliptic (ell.) quadrics of $W(5,2)$ and
    $W(7,2)$.}
  \label{tab:milp-results}
  \footnotesize
  \setlength{\tabcolsep}{3pt}
  \begin{tabular}{@{}lrrrrcr@{}}
    \toprule
    Config. & $n$ & $|V|$ & $|L|$ & $|L^-|$ & MILP & known \\
    \midrule
    doily                   & 2 &  15 &   15 &    3 & $3=3$ & $3$ \\
    magic square            & 2 &   9 &    6 &    1 & $1=1$ & $1$ \\
    whole space             & 3 &  63 &  315 &   90 & $63=63$ & $63$ \\
    hyp.\ quadric        & 3 &  35 &  105 &   27 & $21=21$ & $21$ \\
    eloily                  & 3 &  27 &   45 &   13 & $9=9$ & $9$ \\
    hyp.\ quadric        & 4 & 135 & 1575 &  532 & $251\le 315$ & $315$ \\
    ell.\ quadric        & 4 & 119 & 1071 &  384 & $175\le 315$ & $215$--$315$ \\
    \bottomrule
  \end{tabular}
\end{table}

For $n=2$ the solver closes the gap at the root node in a fraction of
a second and reproduces the known degrees, $d=3$ for the
doily~\cite{deBoutray2022jpa} and $d=1$ for the magic square. In both
cases the optimal assignment returned is the constant one,
$f\equiv+1$, which violates exactly the negative lines. The elliptic
quadric of $W(3,2)$ has $5$ points and no lines, so its degree is $0$.
The known degrees in Table~\ref{tab:milp-results} are those
of~\cite{deBoutray2022jpa} for the three-qubit quadrics,
of~\cite{Muller2024mscs,Saniga2025quantum} for $W(5,2)$, and
of~\cite{Li2026arxiv} for the four-qubit hyperbolic quadric. For
the four-qubit elliptic quadric only bounds are known: at
least a fifth of the lines must be violated~\cite[Theorem~17]{Li2026arxiv},
and the heuristic of~\cite{Muller2025jpa} found an assignment violating
$315$ lines.
Unlike the primal value, the dual bound of a MILP run is a proof:
if it reaches the primal value, it certifies the degree
independently of the literature, and for $n\ge4$ it gives a certified
lower bound on $d$ even if the run does not terminate.

All three-qubit models were solved to optimality as well. The
eloily and the hyperbolic quadric took $2$ and $29$ seconds,
respectively. For the whole space $W(5,2)$ the solver found an
assignment violating $63$ lines after $4.8$ hours, but proving its
optimality took much longer: the dual bound reached $57$ after about
$15$ hours, and the run terminated after $21$ hours and $6.4\times10^6$
branch-and-bound nodes. This is a computer-assisted proof of $d=63$ for
$W(5,2)$ that is independent of the SAT-solver computation
of~\cite{Muller2024mscs} and of the proof of~\cite{Saniga2025quantum}.

For four qubits we ran the models of the two quadrics concurrently and
stopped the runs after about $65$ days, with $4.3\times10^6$ (hyperbolic)
and $3.9\times10^7$ (elliptic) branch-and-bound nodes. The run on the
hyperbolic quadric was started from an assignment violating $315$ lines,
found in an earlier, shorter run of the same model. The
certified lower bounds, $d\ge251$ for the hyperbolic and $d\ge175$ for
the elliptic quadric, are weaker than the bound
$\lceil|L|/5\rceil$ of~\cite[Theorem~17]{Li2026arxiv}, i.e., $315$ and
$215$. The best assignment found for the
elliptic quadric violates $315$ lines, as many as the heuristic
assignment of~\cite{Muller2025jpa}.
Thus, for four qubits, the MILP in its present form does not improve the
known bounds. A natural strengthening is to add the inequalities
$\sum_{\ell\in D}s_\ell\ge3$ for the doilies $D$ of the
configuration (for $\W{n}$, the doilies of its quadrics), which are
valid because every doily of a quadric has
contextuality degree at least $3$~\cite{Li2026arxiv}; by the averaging
argument of~\cite{Li2026arxiv}, the linear relaxation of the
strengthened model is then already at least $|L|/5$. We leave this
strengthened formulation for future research.

Optimal assignments of $W(5,2)$ are not unique. The one found by the
solver sets $f=-1$ on $37$ points and is given in the research data;
an earlier preliminary run found this highly symmetrical optimal assignment,
that attains $d=63$, and sets $f=-1$ on the $27$ points
\begin{quote}
  $IIX$, $IIY$, $IIZ$, $IXI$, $IYI$, $IZI$, $XII$, $YII$, $ZII$,\\
  $XXY$, $XXZ$, $XYX$, $XYY$, $XZX$, $XZZ$, $YXX$, $YXY$, $YYX$, $YYZ$,
  $YZY$, $YZZ$, $ZXX$, $ZXZ$, $ZYY$, $ZYZ$, $ZZX$, $ZZY$
\end{quote}
and $f=+1$ on the other $36$; it violates exactly $63$ of the $315$
lines, which is also checked by the verification script of the research
data. In terms of the line--point
game: Bob answers $f(P)$ for every point $P$, Alice answers $f$ on the
satisfied lines and changes one value on the violated ones, and they
lose with probability $1/3$ exactly when Alice receives a violated
line.

\subsection{Classical bounds for every \texorpdfstring{$n$}{n}: counting the negative lines}
\label{sec:results-classical}

From now on we write $S_{\text{cl}}(G)=\omega(G)$ for the classical
value of a game $G$. In general, the line--point game $G_{L-P}(n)$ is
much easier to handle than the line--line one, because its classical
value is fixed by the contextuality degree,
$S_{\text{cl}}(G_{L-P}(n))=1-d/(3|L|)$ (c.f. Section~\ref{sec:opconstruct}).
The constant assignment $f\equiv+1$ (Bob always answers $+1$) violates
exactly the negative lines, so counting the negative lines gives a lower
bound on the classical winning probability. With the known contextuality
degrees~\cite{deBoutray2022jpa,Muller2024mscs,Saniga2025quantum} we have
\begin{align*}
  S_{\text{cl}}(G_{L-L}(2))&=13/15=1-2/15,\\
  S_{\text{cl}}(G_{L-P}(2))&=14/15=1-1/15,\\
  S_{\text{cl}}(G_{L-P}(3))&=14/15,
\end{align*}
where the first value is that of~\cite{Kelleher2024jpa}; the constant
assignment gives only $S_{\text{cl}}(G_{L-P}(3))\ge1-\frac{90}{315}\cdot\frac13
=1-\frac{2}{21}$. For general $n$, the number of negative lines is the
following.

\begin{proposition}
  \label{prop:negative}
  The space $\W{n}$ has $|L|=(4^n-1)(4^{n-1}-1)/3$ lines, of which
  \begin{equation}
    |L^-|=\frac{2^{n-3}\left(2^n-2\cdot5^n+8^n\right)}{3}
    \label{eq:neglines}
  \end{equation}
  are negative. The ratio $|L^-|/|L|$ is less than $1/2$ and tends to
  $1/2$ as $n\to\infty$.
\end{proposition}

\begin{proof}
  A point $P$ commutes with $4^n/2$ Pauli words, including
  $I^{\otimes n}$ and $P$ itself, so it is collinear with
  $2\cdot4^{n-1}-2$ other points. Each line through $P$ contains two of
  them, so $P$ lies on $r=4^{n-1}-1$ lines. Every line has three points,
  so $|L|=(4^n-1)r/3$.
  Besides
  the result given by the addition over $GF(2)$, the product of two
  Pauli words contains a coefficient from $\{1,-1,i,-i\}$. It is the
  product of the single-qubit coefficients: $\sigma\sigma'=i\sigma''$
  for the pairs $(\sigma,\sigma')\in\{XY,YZ,ZX\}$, $\sigma\sigma'=
  -i\sigma''$ for the pairs $\{YX,ZY,XZ\}$, and the coefficient is $1$
  for the remaining ten pairs $II$, $IX$, $IY$, $IZ$, $XI$, $YI$, $ZI$,
  $XX$, $YY$, $ZZ$. If $o_1$ and $o_2$ denote the numbers of positions
  with pairs of the first and the second kind, the coefficient is
  $i^{\,o_1-o_2}$. Two words commute iff $o_1+o_2$ is even, and then the
  coefficient is $+1$ or $-1$; for the line $\{P,Q,R\}$ with $PQ=cR$ we
  have $PQR=cI$, so $c$ is the sign of the line. For example, for
  $XYZZXY\cdot ZZXYZX$ we have $o_1=2$, $o_2=4$, and the coefficient is
  $-1$.

  We count ordered pairs $(P,Q)$ of commuting words; each line arises
  from $6$ of them, since any of its three points can be first and any
  other second. A negative line needs a positive, even number $2k$ of
  positions with a ``mixed'' pair of the first or second kind; these
  positions can be chosen in $\binom{n}{2k}$ ways, each of them can hold
  $6$ mixed pairs, and each other position can hold one of the $10$ remaining
  pairs. Exchanging the two kinds in one mixed position changes the
  sign, so exactly half of these choices give a negative line. For
  example, for $n=2$ there are $6\cdot6$ possibilities, half of them
  negative, which gives $3$ negative lines; for $n=3$, exactly two
  positions must be mixed, which gives $3\cdot6\cdot6\cdot10/6/2=90$
  negative lines out of $315$. In general,
  \begin{align*}
    |L^-|&=\frac{1}{6\cdot2}\sum_{k=1}^{\lfloor n/2\rfloor}
    \binom{n}{2k}6^{2k}\cdot10^{n-2k}\\
    &=\frac{1}{12}\left(\frac{16^n+4^n}{2}-10^n\right),
  \end{align*}
  which is Eq.~\eqref{eq:neglines}. Finally,
  $|L|-2|L^-|=(2\cdot10^n-6\cdot4^n+4)/12>0$, and the closed forms
  give $|L^-|/|L|\to1/2$; for very large $n$, the fraction of lines
  without mixed positions tends to zero.
\end{proof}

We have checked Eq.~\eqref{eq:neglines} by enumerating the lines for
$n\le5$ ($3$, $90$, $1908$ and $35400$ negative lines). Consequently,
\begin{align}
  S_{\text{cl}}(G_{L-P}(n))&\ge1-\frac{|L^-|}{3|L|} \nonumber\\
  &=1-\frac{2^{n-2}\left(2^n-2\cdot5^n+8^n\right)}
  {3\,(4^n-1)(2^n-2)(2^{n-1}+1)},
  \label{eq:klasszik_also_korlat}
\end{align}
and this lower bound tends to $1-\frac16=\frac56$ for large $n$. This
is the same as the bound following from another simple strategy: for
any assignment at most half of the lines can be violated, since
otherwise Bob can exchange the violated and the satisfied lines by
flipping the signs of all points. In the other direction, at least a
fifth of the lines of $\W{n}$ must be violated for every
$n\ge3$~\cite[Theorem~17]{Li2026arxiv}, and for the doily as well,
so for every $n\ge2$
\begin{equation}
  1-\frac{|L^-|}{3|L|}\le S_{\text{cl}}(G_{L-P}(n))\le\frac{14}{15},
  \label{eq:classical-bounds}
\end{equation}
with equality on the right for $n=2$ and $n=3$, where $d=3$ and
$d=63$. The same upper bound
holds for the line--point games on every quadric with $n\ge3$, by the
same theorem of~\cite{Li2026arxiv}.

Equation~\eqref{eq:classical-bounds} is the main classical result of
this section. The classical value of the line--point game on the whole
space is known exactly only for $n=2,3$, but for every $n$ it lies
between two closed-form bounds: the lower one comes from counting the
negative lines, the upper one from the fifth of the lines. In the
following sections we compare these bounds with the quantum winning
probability under Werner noise. Both the lower and upper bounds
derived so far translate to the respective bounds on the critical fidelity
above which the quantum strategy has an advantage
(Section~\ref{sec:results-robustness}).

\subsection{Quantum winning probability and critical fidelity under Werner noise}
\label{sec:results-quantum}

Consider now the quantum setup described in
Section~\ref{sec:problem-description}: the two players
perform perfect projective measurements of Pauli operators on their
halves of $n$ qubit pairs, each pair in the Werner state of
Eq.~\eqref{eq:werner}. The following theorem holds for both games at
once; its proof treats the line--point and the line--line game
together.

\begin{theorem}
  \label{thm:werner}
  Let $\mathcal C$ be the configuration of the whole space $\W{n}$ or
  of one of its quadrics, with point set $V$, and let $N_k$ be the
  number of points of weight $k$. With the state $\rho_F^{\otimes n}$,
  the quantum strategy wins the line--point and the line--line game on
  $\mathcal C$ with the same probability
  \begin{equation}
    S_Q=\frac{1}{|V|}\sum_{k=1}^{n}N_k\,\pi_k ,
    \label{eq:werner-general}
  \end{equation}
  with $\pi_k$ of Eq.~\eqref{eq:pik}.
\end{theorem}

\begin{proof}
  In both games, each player receives either a line or a point, and the
  questions of the two players always have exactly one common point $P$.
  The players win iff (i) the answer of each player who receives a line
  respects the sign of that line, and (ii) the two answers at $P$ agree.

  (i) holds with certainty, whatever state is measured. If Alice receives
  the line $\{P,Q,R\}$, her three answers are the eigenvalues of the
  commuting operators $P,Q,R$ in a joint measurement, so their product is
  an eigenvalue of $PQR=\epsilon I^{\otimes n}$, i.e., $\epsilon$. If Bob
  receives it, he measures $P^T,Q^T,R^T$, which also commute, and
  $R^TQ^TP^T=(PQR)^T=\epsilon I^{\otimes n}$.

  (ii) With ideal measurement devices, the other observables in a
  player's joint measurement do not affect the statistics of that
  player's answer at $P$: coarse-graining the joint projective
  measurement of commuting observables to the value of $P$ (or $P^T$)
  gives the spectral projectors of $P$ (or $P^T$). Alice's and Bob's
  measurements act on different subsystems, so the joint distribution of
  their answers at $P$ is that of measuring $P$ on Alice's and $P^T$ on
  Bob's qubits. This holds whether a player received a line through $P$
  or $P$ itself, so it holds in both games. By Eq.~\eqref{eq:pik}, the
  answers agree with probability $\pi_{\wt(P)}$.

  Finally, in both games the common point $P$ is uniformly distributed
  on $V$ (Section~\ref{sec:problem-description}): in the line--line game
  by definition, and in the line--point game because every point lies on
  the same number of lines. Averaging $\pi_{\wt(P)}$ over the uniform
  $P$ gives Eq.~\eqref{eq:werner-general} for both games.
\end{proof}

In the doily, $9$ of the $15$ points are double Pauli words such as $XX$ or
$YZ$, with $\pi_2=(F+\lambda)^2+(2\lambda)^2$, and $6$ are single Pauli words
such as $IX$, with $\pi_1=F+\lambda$, so
\begin{equation*}
  S_Q(G_{L-P}(2))=\frac{9}{15}\,\pi_2+\frac{6}{15}\,\pi_1
  =\frac{8}{15}F^2+\frac{7}{15},
\end{equation*}
as in~\cite{Homa2026jpa}. In the usual labelling of the magic square
there are $5$ double and $4$ single Pauli words, and the winning
probability is $\frac{40}{81}F^2+\frac{4}{81}F+\frac{37}{81}$, again
as in~\cite{Homa2026jpa}.  However, as a consequence of
Theorem~\ref{thm:werner}, the quantum winning probability depends on
how the operators of the magic square are chosen. For instance, the
magic square $XX$, $XY$, $XZ$, $YX$, $YY$, $YZ$, $ZX$, $ZY$, $ZZ$
consists of double Pauli words only, and its Werner polynomial
$\pi_2=\frac19\left(8F^2-4F+5\right)$ gives a smaller quantum
advantage.  For the whole three-qubit space,
$S_Q(G_{L-P}(3))=\frac{1}{63}\left(9\pi_1
  +27\pi_2+27\pi_3\right)=\frac{1}{63}\left(32F^3+31\right)$. In
general:

\begin{proposition}
  \label{prop:SQ}
  For every $n\ge2$, the quantum winning probability of both
  games on the whole space $\W{n}$ is
  \begin{align}
    S_Q(G_{L-P}(n))&=S_Q(G_{L-L}(n)) \nonumber\\
    &=\frac{1}{4^n-1}\sum_{k=1}^n3^k\binom{n}{k}
    \nonumber\\
    &\quad\times\sum_{j=0}^{\lfloor k/2\rfloor}\binom{k}{2j}
    (2\lambda)^{2j}(F+\lambda)^{k-2j} \nonumber\\
    &=c_1(n)F^n+c_2(n),
    \label{eq:allitas}
  \end{align}
  where
  \begin{align*}
    c_1(n)&=\frac{4^n}{2(4^n-1)},\\
    c_2(n)&=\frac{4^n-2}{2(4^n-1)}=c_1(n)-\frac{1}{4^n-1}.
  \end{align*}
\end{proposition}

\begin{proof}
  By Theorem~\ref{thm:werner}, both games are won with the probability
  of Eq.~\eqref{eq:werner-general}, so it remains to evaluate it for the
  whole space. In Eq.~\eqref{eq:werner-general}, $k$ is the number of positions
  where the operator is not the identity. These $k$ positions can be
  chosen in $\binom{n}{k}$ ways, and each of them can hold three kinds
  of operators, so $N_k=3^k\binom{n}{k}$, and there are $4^n-1$ points
  in total; this gives the first form. To sum it, we use the binomial
  theorem in the forms
  \begin{equation}
    \sum_{j=0}^{\lfloor k/2\rfloor}\binom{k}{2j}a^{2j}b^{k-2j}
    =\frac{(b+a)^k+(b-a)^k}{2}
    \label{eq:formula1}
  \end{equation}
  and
  \begin{equation}
    \sum_{k=1}^{n}\binom{n}{k}x^k=(1+x)^n-1.
    \label{eq:formula3}
  \end{equation}
  Equation~\eqref{eq:formula1} follows by adding the binomial expansions
  of $(b+a)^k$ and $(b-a)^k$, in which the odd powers of $a$ cancel.
  With $a=2\lambda=(2-2F)/3$ and $b=F+\lambda=(1+2F)/3$ we have $b+a=1$
  and $b-a=(4F-1)/3$, so the inner sum is
  $\frac12\bigl[1+\bigl(\frac{4F-1}{3}\bigr)^k\bigr]$, and
  Eq.~\eqref{eq:formula3} with $x=3$ and $x=4F-1$ gives
  \begin{align*}
    S_Q&=\frac{1}{2(4^n-1)}\sum_{k=1}^n\binom{n}{k}
    \left[3^k+(4F-1)^k\right]\\
    &=\frac{(4^n-1)+(4^nF^n-1)}{2(4^n-1)}
    =\frac{4^nF^n+4^n-2}{2(4^n-1)}.
  \end{align*}
\end{proof}

For large $n$, $S_Q\approx(1+F^n)/2$, i.e., the quantum winning
probability is governed by the fidelity $F^n$ of the whole shared
state.

For the quadrics, Theorem~\ref{thm:werner} requires the numbers $N_k$
of points of each weight. They depend on the seed only through the
number of its $Y$ factors.

\begin{proposition}
  \label{prop:Nk}
  Let $\mathcal Q_S$ be a quadric of $\W{n}$ whose seed $S$ contains $j$
  factors $Y$ ($0\le j\le n$). Then, for every $1\le k\le n$, the
  number of points of $\mathcal Q_S$ of weight $k$ is
  \begin{equation}
    N_k=\frac{1}{2}\sum_{b=0}^{k}\binom{n-j}{k-b}\binom{j}{b}
    \left(3^k+(-3)^b\right).
    \label{eq:Nkeq}
  \end{equation}
\end{proposition}

\begin{proof}
  Recall that $P$ is a point of $\mathcal Q_S$ iff either $P$ commutes
  with $S$ and contains an even number of $Y$'s, or $P$ anticommutes with
  $S$ and contains an odd number of $Y$'s
  (Section~\ref{sec:opconstruct}).

  (a) First we show that $N_k$ depends only on $j$. Let $S'$ differ from $S$ in a
  single position $m$, where $S$ has $I$ and $S'$ has $\sigma\in\{X,Z\}$.
  A word $P$ whose $m$-th factor commutes with $\sigma$ (i.e., is $I$ or
  $\sigma$) has the same commutation relation with $S$ as with $S'$, so it
  is a point of $\mathcal Q_S$ iff it is a point of $\mathcal Q_{S'}$.
  The other two possible factors anticommute with $\sigma$, and since
  $\sigma\neq Y$, exactly one of them is $Y$. Exchanging these two
  factors in position $m$ changes the parity of the number of $Y$'s and
  the commutation relation with $S'$ at the same time. Hence it maps the
  remaining points of $\mathcal Q_S$ bijectively onto the remaining
  points of $\mathcal Q_{S'}$. This bijection preserves the weight.
  Repeating the step position by position, every seed with $j$ factors
  $Y$ gives the same numbers $N_k$ as the seed
  $I^{\otimes(n-j)}\otimes Y^{\otimes j}$.

  (b) Next let us move towards the derivation of
  Eq.~\eqref{eq:Nkeq}. Let $S=I^{\otimes(n-j)}\otimes Y^{\otimes
    j}$. Call the last $j$ positions the $Y$-part, and the first $n-j$
  positions the $I$-part. Let a word $P$ of weight $k$ have $b$
  non-identity factors in the $Y$-part, $y$ of them equal to $Y$, and
  $y'$ factors $Y$ in the $I$-part. Then $P$ commutes with $S$ iff the
  number $b-y$ of its $X$ and $Z$ factors in the $Y$-part is even. So
  $P$ is a point of $\mathcal Q_S$ iff $y+y'\equiv b-y$, i.e., iff
  $y'\equiv b\pmod 2$. The $b$ positions in the $Y$-part can be chosen
  in $\binom{j}{b}$ ways and filled in $3^b$ ways. The $k-b$ positions
  in the $I$-part can be chosen in $\binom{n-j}{k-b}$ ways and filled
  with non-identity factors whose number of $Y$'s has the parity of
  $b$. Therefore
  \begin{equation}
    N_k=\sum_{b=0}^{k}\binom{n-j}{k-b}\binom{j}{b}\,3^b\,p_b(k-b),
    \label{eq:Nkproof}
  \end{equation}
  where $p_b(i)$ is the number of words of length $i$ over $\{X,Y,Z\}$
  in which the number of $Y$'s has the parity of $b$.

  (c) Finally, let us compute $p_b(i)$. Let $e(i)$ and $o(i)$ be the
  numbers of words of length $i$ over $\{X,Y,Z\}$ with an even and an
  odd number of $Y$'s, respectively.  Then $e(0)=1$ and
  $o(0)=0$. Appending a letter gives the recurrence
  $e(i+1)=2e(i)+o(i)$ and $o(i+1)=2o(i)+e(i)$, whose solution is
  $e(i)=\frac12(3^i+1)$ and $o(i)=\frac12(3^i-1)$. Hence
  $p_b(i)=\frac12\bigl(3^i+(-1)^b\bigr)$, and substituting it into
  Eq.~\eqref{eq:Nkproof} gives Eq.~\eqref{eq:Nkeq}.
\end{proof}

The factors $I$, $X$ and $Z$ of the seed play the same role. For example,
the seeds $IX$ and $XX$ give the same numbers $N_k$, although they contain
different numbers of identity factors. The parity of $j$ fixes the type:
the quadric is hyperbolic for even and elliptic for odd $j$. The
quadrics of $\W{n}$ therefore fall into at most $n+1$ classes with
respect to the numbers $N_k$, labelled by $j=0,\dots,n$; for $n\le8$
the $n+1$ classes are all different. We have checked
Eq.~\eqref{eq:Nkeq} against all seeds for $n\le8$ by enumeration.

Summing Eq.~\eqref{eq:werner-general} with Eq.~\eqref{eq:Nkeq} gives
the quantum winning probability on every quadric in closed form,
generalizing Proposition~\ref{prop:SQ}.

\begin{corollary}
  \label{cor:quadricSQ}
  With the notation of Proposition~\ref{prop:Nk}, the quantum winning
  probability of both games on the quadric $\mathcal Q_S$ is
  \begin{equation}
    S_Q=\frac12+\frac{(4F)^n+\left(\frac{2+4F}{3}\right)^{n-j}
    (2-4F)^j-2}{4|V|},
    \label{eq:quadricSQ}
  \end{equation}
  where $|V|=(2^n-1)(2^{n-1}+1)$ for even $j$ (hyperbolic) and
  $|V|=(2^n+1)(2^{n-1}-1)$ for odd $j$ (elliptic).
\end{corollary}

\begin{proof}
  As in the proof of Proposition~\ref{prop:SQ},
  $\pi_k=\frac12(1+t^k)$ with $t=(4F-1)/3$. Summing Eq.~\eqref{eq:Nkeq}
  over all $0\le k\le n$ with the binomial theorem gives
  \begin{align*}
    &\sum_{k=0}^n\frac12\sum_{b=0}^{k}\binom{n-j}{k-b}\binom{j}{b}
    \left(3^k+(-3)^b\right)t^k\\
    &\quad=\frac{(1+3t)^n+(1+t)^{n-j}(1-3t)^j}{2},
  \end{align*}
  in which the $k=0$ term equals $1$. With $1+3t=4F$,
  $1+t=(2+4F)/3$, $1-3t=2-4F$, and $\sum_kN_k=|V|$, we obtain
  $S_Q=\frac{1}{2|V|}\sum_kN_k(1+t^k)=\frac12+\frac{1}{2|V|}\sum_{k\ge1}N_kt^k$,
  which is Eq.~\eqref{eq:quadricSQ}.
\end{proof}

The Werner polynomials of the appendix are special cases of
Eq.~\eqref{eq:quadricSQ}. The coefficient of $F^n$ is
$\bigl(4^n+(4/3)^{n-j}(-4)^j\bigr)/(4|V|)$, which vanishes iff $j=n$ is
odd. This explains why the three-qubit elliptic quadric with seed $YYY$
gives a polynomial of degree two. More generally, for $j=n$,
Eq.~\eqref{eq:Nkeq} gives $N_k=0$ for every odd $k$: the quadric with
seed $Y^{\otimes n}$ consists of words of even weight only.

Let us turn our attention to the critical fidelity. With perfect Bell
pairs, the quantum strategy wins with certainty, whereas with completely
mixed states it is no better than guessing. In between there is a
threshold fidelity of the individual pairs above which the quantum
strategy beats every classical one. This threshold is the quantity
relevant for an experiment, since it tells how good the entangled pairs
have to be for the quantum advantage to be observable. Its existence and
uniqueness follow from monotonicity.
For $F\ge1/4$, the quantum winning probability increases strictly with
$F$ from $1/2$ to $1$, since each $\pi_k=\frac12\bigl[1+\bigl(\frac{4F-1}{3}\bigr)^k\bigr]$
does. The classical value is at least $2/3$: at most half of the lines
can be violated, so $S_{\text{cl}}(G_{L-P})\ge5/6$, and
$S_{\text{cl}}(G_{L-L})\ge2/3$ by
Proposition~\ref{prop:sym-asym}(a). For a contextual configuration it is
below $1$, since a perfect classical strategy would give a noncontextual
assignment satisfying every line. For $F<1/4$, every $\pi_k$ is at most
$5/9<2/3$, so the quantum strategy is worse than the classical one.

 Hence there is a unique
\emph{critical fidelity} $\tilde F$ at which $S_Q=S_{\text{cl}}$, and the quantum strategy
beats every classical strategy iff $F>\tilde F$. We write
$\tilde F(G)$ for the critical fidelity of the game $G$. To treat the
two games on the whole space together, let $G_\alpha(n)$ denote
$G_1(n)=G_{L-P}(n)$ and $G_2(n)=G_{L-L}(n)$, i.e., $\alpha=1$ for the
line--point and $\alpha=2$ for the line--line game. Since $S_Q$ is
increasing, a lower bound on $S_{\text{cl}}$ gives a lower bound on
$\tilde F$, and an upper bound on $S_{\text{cl}}$ gives an upper bound on it.

\begin{figure}[htbp]
  \centering
  \includegraphics[width=\columnwidth]{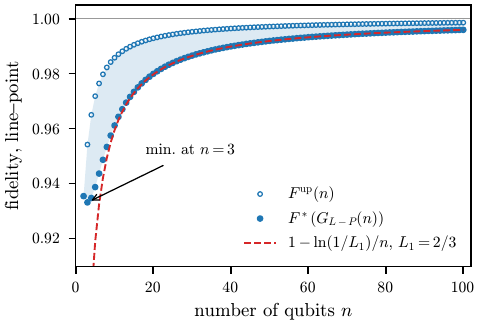}

  \includegraphics[width=\columnwidth]{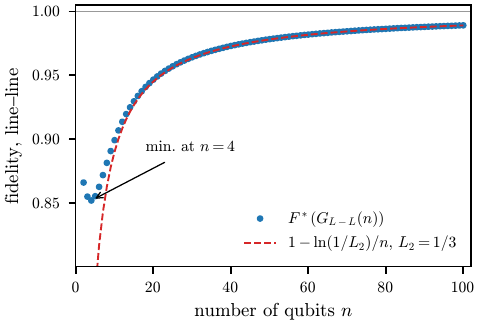}
  \caption{Lower bounds $F^*(G_\alpha(n))$ of Eq.~\eqref{eq:also_korlat}
    on the critical fidelity of the line--point ($\alpha=1$, top) and
    line--line ($\alpha=2$, bottom) games on the whole space $\W{n}$ as
    functions of the
    number of qubits, together with the bound $1-\ln(1/L_\alpha)/n$ of
    Proposition~\ref{prop:error}. For the line--point game, the upper
    bound $F^{\rm up}(n)$ of Eq.~\eqref{eq:Fup} is also shown; the
    exact critical fidelity lies in the shaded band. The lower bounds
    have their minimum at $n=3$ and $n=4$, respectively, and then
    increase monotonically towards one. The figure illustrates that, in
    the presence of noise, it is not worth playing these games
    with Werner states on many qubits.}
  \label{fig:fstar}
\end{figure}

For the line--line game, the classical loss probability is at most twice
that of the line--point one (Proposition~\ref{prop:sym-asym}(a) in
Section~\ref{sec:results-symmetric-asymmetric}), so
Eq.~\eqref{eq:klasszik_also_korlat} gives the lower bound
\begin{equation}
  S_{\text{cl}}(G_\alpha(n))\ge1-\frac{\alpha\,|L^-|}{3|L|}
  \label{eq:alpha-lower}
\end{equation}
for both values of $\alpha$. Solving $S_Q=1-\alpha|L^-|/(3|L|)$ with
Proposition~\ref{prop:SQ} gives the lower bound
$F^*(G_\alpha(n))\le\tilde F(G_\alpha(n))$, where
\begin{equation}
  F^*(G_\alpha(n))^n
  =\frac{(4^n-1)\left(1-\frac{2\alpha|L^-|}{3|L|}\right)+1}{4^n}.
  \label{eq:also_korlat}
\end{equation}
Written out explicitly, for $\alpha=1$,
\begin{equation*}
  F^*(G_{L-P}(n))^n=\frac{a_n\,(4^n-1)^{-1}}
  {6\,(2^{n-1}+1)(2^n-2)\,4^n},
\end{equation*}
where $a_n=2\cdot64^n-15\cdot16^n+2\cdot40^n+13\cdot4^n-2\cdot10^n$.
For $n=2$, and for $n=3$ in the line--point game, the classical value is
known, and the critical fidelity is exact:
$\tilde F(G_{L-P}(2))=\sqrt{7/8}\approx0.935$,
$\tilde F(G_{L-L}(2))=\sqrt{3}/2\approx0.866$, and
$\tilde F(G_{L-P}(3))=\sqrt[3]{6950}/20\approx0.954$. The lower bound
$F^*(G_\alpha(n))$ is shown in Fig.~\ref{fig:fstar}.

Tables~\ref{tab:kvantum_eredmenyek}
and~\ref{tab:kvantum_eredmenyek_szimmetrikus} compare the critical
fidelities of the games on the whole space (TDG, total doily game) and
on its quadrics (HDG and EDG, hyperbolic and elliptic doily games) for
two and three qubits. By Proposition~\ref{prop:Nk}, the quadrics of a
given type fall into classes according to the number $j$ of $Y$'s in
the seed: for $n=2$ and $n=3$ these are the hyperbolic classes $j=0$
and $j=2$ (labelled $1.$ and $2.$) and, for $n=3$, the elliptic
classes $j=1$ and $j=3$. Appendix~\ref{App:werner} lists their Werner
polynomials. The two-qubit elliptic quadrics contain no lines.  For
the line--point games, the contextuality degrees $3$, $1$, $63$, $21$
and $9$ of the doily, the magic square, the three-qubit space and the
three-qubit hyperbolic and elliptic
quadrics~\cite{deBoutray2022jpa,Muller2024mscs,Saniga2025quantum},
respectively, give exact critical fidelities. For the line--line
games, the classical value is known for the doily and the magic
square~\cite{Kelleher2024jpa, Aravind2002fpl,Brassard2005fp}; for
three qubits the table gives the lower bounds from
Proposition~\ref{prop:sym-asym}, and for the whole space it gives the
better bound $31/35$ that follows from the explicit strategy of
Section~\ref{sec:results-symmetric-asymmetric}.

\begin{table}[htbp]
  \centering
  \caption{Critical fidelities that guarantee quantum advantage for
    $n=2$ and $n=3$, line--point games. ``TDG'' stands for the total
    (complete) doily game. All values are exact. The table shows that
    hyperbolic and elliptic configurations that are classically
    equivalent are no longer equivalent quantumly. 1.\ and 2.\ HDG
    (hyperbolic doily game): seeds $IX$ and $YY$ ($n=2$), $XXX$ and
    $XYY$ ($n=3$); 1.\ and 2.\ EDG (elliptic doily game): seeds $XXY$
    and $YYY$.}
  \label{tab:kvantum_eredmenyek}
  \begin{tabular}{llcc}
    \toprule
    \textbf{Case} & \textbf{Notation} & $n=2$ & $n=3$ \\
    \midrule
    TDG & $\tilde F_T$ & $0.935$ & $0.954$ \\
    1. HDG & $\tilde F_{H1}$ & $0.945$ & $0.953$ \\
    2. HDG & $\tilde F_{H2}$ & $0.957$ & $0.957$ \\
    1. EDG & $\tilde F_{E1}$ & --- & $0.954$ \\
    2. EDG & $\tilde F_{E2}$ & --- & $0.948$ \\
    \bottomrule
  \end{tabular}
\end{table}

\begin{table}[htbp]
  \centering
  \caption{Critical fidelities that guarantee quantum advantage for
    $n=2$ and $n=3$, line--line games, with the seeds of
    Table~\ref{tab:kvantum_eredmenyek}. The values for $n=2$ are exact,
    those for $n=3$ are lower bounds (rounded down): from the strategy of
    Section~\ref{sec:results-symmetric-asymmetric} for the TDG, and
    from Proposition~\ref{prop:sym-asym} for the quadrics.}
  \label{tab:kvantum_eredmenyek_szimmetrikus}
  \begin{tabular}{llcc}
    \toprule
    \textbf{Case} & \textbf{Notation} & $n=2$ & $n=3$ \\
    \midrule
    TDG & $\tilde F_T$ & $0.866$ & $\ge0.918$ \\
    1. HDG & $\tilde F_{H1}$ & $0.887$ & $\ge0.901$ \\
    2. HDG & $\tilde F_{H2}$ & $0.911$ & $\ge0.910$ \\
    1. EDG & $\tilde F_{E1}$ & --- & $\ge0.903$ \\
    2. EDG & $\tilde F_{E2}$ & --- & $\ge0.892$ \\
    \bottomrule
  \end{tabular}
\end{table}

An important observation is that hyperbolic and elliptic games often
exhibit identical classical winning probabilities: the three-qubit
hyperbolic and elliptic quadrics and the whole space $W(5,2)$ all have
the classical value $14/15$ in the line--point game, since they all
violate exactly a fifth of their lines, and all quadrics of the same
type are even equivalent under the Clifford group
(Section~\ref{sec:opconstruct}).  The quantum winning probabilities
are different though: by Theorem~\ref{thm:werner}, the quantum winning
probability depends on the numbers of points of each weight; this is
not preserved by a Clifford unitary acting on all $n$ qubits. The
noise acts independently on the qubit pairs and thereby singles out
the tensor-product structure, which the geometry of $\W{n}$ does not
reflect. Since $\pi_k$ decreases with $k$ for $F\ge1/4$,
configurations with many low-weight observables tend to be more
robust.

This is an important observation, even if it looks innocent: the
quantum winning probability with noisy resources differs for games
that have identical classical winning probabilities. On this basis,
the games in question can be classified in a way that is finer than
what is available based on the classical winning probabilities. From
an experimental perspective, the choice among configurations
exhibiting identical classical winning probabilities can thus be
optimized for the noise of the available resource. The same holds for
four qubits, where the contextuality degree $315$ of the hyperbolic
quadric~\cite{Li2026arxiv} gives the critical fidelities $0.964$,
$0.966$ and $0.967$ for the three classes $j=0,2,4$ of hyperbolic
quadrics, respectively (c.f. Appendix~\ref{App:werner}).

\subsection{Robustness of the quantum advantage with growing qubit number}
\label{sec:results-robustness}

For motivation, consider first $n=3$ as an example: the exact value of
the critical fidelity of the line--point game is the root of
\begin{equation*}
  \frac{14}{15}-\frac{1}{63}\left(32F^3+31\right)=0,
\end{equation*}
namely $\tilde F(G_{L-P}(3))=\sqrt[3]{6950}/20\approx0.95418$, whereas
Eq.~\eqref{eq:also_korlat} gives the lower bound
$F^*(G_{L-P}(3))=\sqrt[3]{52}/4\approx0.93312$ for the same situation. At
this point it is worth introducing the error
\begin{equation*}
  \Delta_F(G_\alpha(n))=\tilde F(G_\alpha(n))-F^*(G_\alpha(n))\ge0
\end{equation*}
of the lower bound. For $n=3$, $\Delta_F(G_{L-P}(3))\approx0.021$, a
relative error of $2.2\,\%$. Apart from $n=2,3$, exact classical values
are not known. Hence it is important to learn how accurately the lower
bounds of Eq.~\eqref{eq:also_korlat} estimate the critical fidelity for
$n>3$. The following proposition answers this question with a bound that
holds for every $n$.

\begin{proposition}
  \label{prop:error}
  Let $\alpha\in\{1,2\}$. Then
  $\lim_{n\to\infty}F^*(G_\alpha(n))^n=L_\alpha$ with $L_1=2/3$ and
  $L_2=1/3$, and for every $n\ge2$
  \begin{align}
    0\le\Delta_F(G_\alpha(n))&\le1-F^*(G_\alpha(n)) \nonumber\\
    &\le\frac{\ln(1/L_\alpha)}{n}.
    \label{eq:fo_allitas}
  \end{align}
  In particular, $\lim_{n\to\infty}F^*(G_\alpha(n))=
  \lim_{n\to\infty}\tilde F(G_\alpha(n))=1$.
\end{proposition}

\begin{proof}
  Let $A_n=F^*(G_\alpha(n))^n$. For $\alpha=1$, keeping the dominant
  terms in the explicit form of $A_n$, the numerator behaves as
  $2\cdot64^n\cdot2\cdot4^n=2^{8n+2}$ and the denominator as
  $12\cdot2^{n-1}\cdot2^n\cdot2^{4n}\cdot2^{2n}=12\cdot2^{8n-1}$, so
  $A_n\to2^{8n+2}/(12\cdot2^{8n-1})=2/3=L_1$. In general,
  $|L^-|/|L|\to1/2$ (Proposition~\ref{prop:negative}) in
  Eq.~\eqref{eq:also_korlat} gives $A_n\to1-\alpha/3=L_\alpha$.
  Moreover, $|L^-|/|L|<1/2$ gives
  $1-2\alpha|L^-|/(3|L|)>L_\alpha$, so
  $A_n>L_\alpha+(1-L_\alpha)4^{-n}>L_\alpha$ for every $n$. Since
  $e^x\ge1+x$,
  \begin{align*}
    F^*(G_\alpha(n))&=\exp\left(\frac{\ln A_n}{n}\right)
    \ge1+\frac{\ln A_n}{n}\\
    &\ge1-\frac{\ln(1/L_\alpha)}{n}.
  \end{align*}
  Finally, $F^*\le\tilde F\le1$ gives $\Delta_F\le1-F^*$.
\end{proof}

An equivalent formulation of the proposition is that if we use
$F^*(G_\alpha(n))$ from the lower bound of
Eq.~\eqref{eq:klasszik_also_korlat}, the error is not larger
than the right-hand side of Eq.~\eqref{eq:fo_allitas}, a quantity that
decreases with $n$. The bound holds for every $n$, not only
asymptotically; Fig.~\ref{fig:fstar} shows that $F^*(G_\alpha(n))$
approaches the curve $1-\ln(1/L_\alpha)/n$ already for moderate $n$,
especially for $\alpha=1$.

Let us now derive an upper bound for the line--point game on the whole space.
In this case, the bound in Eq.~\eqref{eq:classical-bounds}
from the fifth of the lines gives an upper bound on the critical
fidelity as well. Using Proposition~\ref{prop:SQ}, the equation
$S_Q(G_{L-P}(n))=14/15$ yields the simple expression
\begin{equation}
  F^{\rm up}(n)=\left(\frac{13+2\cdot4^{-n}}{15}\right)^{1/n},
  \label{eq:Fup}
\end{equation}
and thus
\begin{equation}
  F^*(G_{L-P}(n))\le\tilde F(G_{L-P}(n))\le F^{\rm up}(n).
  \label{eq:sandwich}
\end{equation}
The same argument applies to the line--point game on every quadric with
$n\ge3$: by~\cite[Theorem~17]{Li2026arxiv} its classical value is at
most $14/15$, so the root of $S_Q=14/15$, with $S_Q$ of
Corollary~\ref{cor:quadricSQ}, is an upper bound on its critical
fidelity. For the four-qubit hyperbolic quadrics, whose classical value
is exactly $14/15$, this root is the critical fidelity itself
(c.f. Appendix~\ref{App:werner}).

For the line--line game, no upper bound on the critical fidelity is known
yet. The upper bound is what an experiment needs: a fidelity above
$F^{\rm up}(n)$ guarantees quantum advantage in the line--point game,
whatever the exact classical value is. The two bounds are close to each
other already for small $n$:

\begin{proposition}
  \label{prop:practical}
  For every $n\ge2$, the critical fidelity of the line--point game
  $G_{L-P}(n)$ is located by Eq.~\eqref{eq:sandwich} to within
  $F^{\rm up}(n)-F^*(G_{L-P}(n))\le0.034$, i.e., to within $3.6\,\%$ of its
  value; for $n\ge14$ to within $2\,\%$. Moreover, with the standard
  quantum strategy, $\tilde F(G_{L-P}(n))\ge0.9347$ for every $n\ge3$,
  whereas $\tilde F(G_{L-P}(2))=0.9354$.
\end{proposition}

\begin{proof}
  For $2\le n\le2000$ we have evaluated the closed forms of
  Eqs.~\eqref{eq:also_korlat} and~\eqref{eq:Fup} exactly; the largest
  difference is $0.0331$ at $n=5$, the difference relative to
  $F^*(G_{L-P}(n))\le\tilde F(G_{L-P}(n))$ is at most $3.53\,\%$, and it is
  below $2\,\%$ for $n\ge14$. For $n>2000$, the
  difference is at most $1-F^*(G_{L-P}(n))\le\ln(3/2)/n<0.0003$ by
  Proposition~\ref{prop:error}. For the second statement,
  $\tilde F(G_{L-P}(3))=0.954$; for $n=4,5,6$, $F^*(G_{L-P}(n))=0.9347$,
  $0.9387$, $0.9436$; and for $n\ge7$, $F^*(G_{L-P}(n))>(2/3)^{1/n}\ge
  0.9437$ by the proof of Proposition~\ref{prop:error}.
\end{proof}

Table~\ref{tab:practical} lists the bounds for small $n$. Their
practical implications are apparent: for four qubits, with the standard strategy, a per-pair
fidelity below $0.9347$ certainly does not give quantum advantage,
while a fidelity above $0.9651$ certainly does.

\begin{table}[htbp]
  \centering
  \caption{Bounds on the critical fidelity of the games on the whole
    space $\W{n}$ for
    small $n$: the lower bound $F^*$ of Eq.~\eqref{eq:also_korlat} and,
    for the line--point game, the upper bound $F^{\rm up}$ of
    Eq.~\eqref{eq:Fup}; for the line--line game, the lower bound
    $F^{**}$ that follows from Eq.~\eqref{eq:sym-asym-bodor}. Lower
    bounds are rounded down, upper bounds up. For $n=2$ the bounds are
    exact; for $n=3$ the exact line--point value is $0.9542$, and the
    line--line entry uses the classical bound $31/35$ of
    Section~\ref{sec:results-symmetric-asymmetric} instead of
    Eq.~\eqref{eq:sym-asym-bodor}.}
  \label{tab:practical}
  \begin{tabular}{@{}cccc@{}}
    \toprule
    $n$ & $F^*(G_{L-P}(n))$ & $F^{\rm up}(n)$ & $F^{**}(G_{L-L}(n))$ \\
    \midrule
    2 & 0.9354 & 0.9355 & 0.8660 \\
    3 & 0.9331 & 0.9542 & 0.9185 \\
    4 & 0.9347 & 0.9651 & 0.8712 \\
    5 & 0.9387 & 0.9719 & 0.8805 \\
    6 & 0.9436 & 0.9765 & 0.8903 \\
    8 & 0.9533 & 0.9823 & 0.9088 \\
    10 & 0.9611 & 0.9858 & 0.9237 \\
    15 & 0.9733 & 0.9906 & 0.9474 \\
    20 & 0.9799 & 0.9929 & 0.9602 \\
    \bottomrule
  \end{tabular}
\end{table}

Consider now the consequences of the bounds and their and their
physical interpretation.  By the squeeze theorem, the error $\Delta_F$
of the lower bound of Eq.~\eqref{eq:also_korlat} with respect to the
critical fidelity $\tilde F(G_{L-P}(n))$, which is unknown to us for
$n\ge4$, tends to zero as the number of qubits grows; moreover, this
is not only an asymptotically good estimate: the relative error is at
most a few percent already for small $n$
(Proposition~\ref{prop:practical}).

Physically it means that with tensor products of Werner states of
equal fidelity, the quantum advantage over the optimal classical
strategy can always be achieved in these games. However, the more
qubits we play with, the more sensitive it is to noise. Already for
the doily the critical fidelity is $0.935$, for three qubits it is
$0.954$, and with the standard strategy no line--point game on the
whole space of more qubits tolerates noticeably more noise than the
doily (Proposition~\ref{prop:practical}). The reason is that the
fidelity $F^n$ of the whole shared state has to stay above a constant:
the critical value of $F^n$ is between $2/3$ and $7/8$ for the
line--point game, by Eqs.~\eqref{eq:fo_allitas} and~\eqref{eq:Fup},
respectively.  For an experiment aiming at the demonstration of
quantum advantage with such games using more qubits, the use of
products of identical Werner states and ideal projective measurements
is therefore not the best choice, unless a technology for strongly
reducing the noise is available. It remains an open question whether
the use of more general density operators or measurements can overcome
this issue.

We remark here that
Equations~\eqref{eq:also_korlat} and~\eqref{eq:Fup} also give the rate
at which the critical fidelity tends to one: $1-\tilde F(G_{L-P}(n))$
is between $\ln(15/13)/n$ and $\ln(3/2)/n$ up to terms of order
$1/n^2$. For the experimentally relevant small values of $n$, however,
the bounds of Table~\ref{tab:practical} are more informative.

\subsection{Line--line versus line--point game bounds}
\label{sec:results-symmetric-asymmetric}

The classical values of the line--line game and of the line--point
game have so far only been computed case by case, e.g.,
in~\cite{Kelleher2024jpa} for $n=2$. Hence, related structural
properties can be of use. For instance, so far in
Section~\ref{sec:results-classical} we have proven that the classical
loss probability of the line--point game is unconditionally at most
$1/6$: for every configuration, $d(\mathcal C)\le|L|/2$, so
$1-\omega_{L-P}(\mathcal C) \le1/6$.  Now we go further with the investigation of the
relation of line--point and line--line games by proving that the
classical loss of a line--line game is bounded by a function of the
respective line--point one.  Let
$p=1-\omega_{L-P}(\mathcal C)=d(\mathcal C)/(3|L|)$ denote the optimal
classical loss probability of the line--point game.

\begin{proposition}
  \label{prop:sym-asym}
  Let $\mathcal C$ be a configuration in which every point lies on the
  same number $r\ge2$ of lines. Then
  \begin{equation}
    1-\omega_{L-L}(\mathcal C)\le\min\left\{2p,\
    \frac{r}{r-1}\,2p(1-p)\right\}.
    \label{eq:sym-asym}
  \end{equation}
\end{proposition}

\begin{proof}
  Let $f$ be an assignment violating $d=d(\mathcal C)$ lines, and let
  Alice's answers in the line--point game be $f$ on the satisfied lines
  and $f$ with one value changed on each violated line; with Bob
  answering $f$, this strategy loses with probability $p$. In the
  line--line game, let both players answer a line as Alice does. These
  answers respect the signs of the lines, and the players lose iff
  exactly one of their two answers at the common point $P$ differs from
  $f(P)$.

  (a) The players can lose only if one of the two lines has its changed
  value at $P$. Since $P$ is uniform on $V$ and each line is uniform on
  the $r$ lines through $P$, each pair (line, $P$) is uniform on the
  $r|V|=3|L|$ incidental pairs, so each of the two events has probability
  $d/(3|L|)=p$.

  (b) For a point $i$, let $v_i$ be the number of lines through $i$ on
  which Alice's answer at $i$ differs from $f(i)$, and $p_i=v_i/r$. Of
  the $r(r-1)$ ordered pairs of distinct lines through $i$,
  $2v_i(r-v_i)$ are lost, so the loss probability at $i$ is
  $q_i=\frac{r}{r-1}\,2p_i(1-p_i)$. The common point is uniform, and so
  is the incidental pair (line, point) in the line--point game, hence
  $1-\omega_{L-L}\le\frac{1}{|V|}\sum_iq_i$ and $p=\frac{1}{|V|}\sum_ip_i$.
  As $2x(1-x)$ is a concave function, $\frac1{|V|}\sum_i2p_i(1-p_i)\le
  2p(1-p)$.
\end{proof}

The bound (b) is attained if all $p_i$ are equal. For the magic square
($r=2$, $p=1/18$) and the doily ($r=3$, $p=1/15$), the optimal
strategies concentrate the losses on a few points: for the magic square
$p_i=0$ at eight points and $p_i=1/2$ at one, and for the doily
$p_i=0$ at twelve points and $p_i=1/3$ at three. The loss
$\frac1{|V|}\sum_iq_i$ is then $1/9$ and $2/15$, respectively, which
are exactly the known values $\omega_{L-L}=8/9$ and
$\omega_{L-L}=13/15$~\cite{Aravind2002fpl,Brassard2005fp,Kelleher2024jpa};
in both cases the bound (a) is also attained. In general it is worth
concentrating the losses around a few ``bad points'', since this
decreases the loss of the line--line game.

For the whole three-qubit space this gives an explicit strategy that is
better than both bounds of Proposition~\ref{prop:sym-asym}. Take the
optimal assignment $f$ of Section~\ref{sec:methods-milp} with $f=-1$ on
the $27$ listed points. Each of the $63$ lines violated by $f$ passes
through exactly one of the $21$ points
\begin{quote}
  $IIX$, $IIZ$, $IXI$, $IZI$, $XII$, $ZII$,
  $IXZ$, $IZX$, $XIZ$, $ZIX$, $XZI$, $ZXI$,
  $IYY$, $YIY$, $YYI$,
  $XXZ$, $ZZX$, $XZX$, $ZXZ$, $ZXX$, $XZZ$,
\end{quote}
and each of these $21$ ``bad points'' lies on exactly $3$ violated lines.
A player who receives a line answers $f$ if the line is satisfied; if it
is violated, she or he answers $f$ with the value changed at its bad
point. The players can lose only if the common point $P$ of their lines
is a ``bad point'', which happens with probability $1/3$. In that case,
$3$ of the $r=15$ lines through $P$ are violated, and they win iff both
lines are violated or both are satisfied, i.e., with probability
$(3\cdot2+12\cdot11)/(15\cdot14)=138/210$. Hence the loss is
$\frac13\cdot\frac{72}{210}=\frac{4}{35}\approx0.114$, smaller than
the bound $2p=2/15\approx0.133$ of (a). In the notation of the proof,
$p_i=1/5$ at the ``bad points'' and $p_i=0$ elsewhere, and the loss is
$\frac1{|V|}\sum_iq_i$. Therefore
$S_{\text{cl}}(G_{L-L}(3))\ge31/35$, and the critical fidelity of the
line--line game on $W(5,2)$ is at least $0.918$
(Tables~\ref{tab:kvantum_eredmenyek_szimmetrikus}
and~\ref{tab:practical}). The properties of the $21$ points and the loss
$4/35$ were checked by computer, by evaluating the strategy on all
questions.

Part (a) gives Eq.~\eqref{eq:alpha-lower} for $\alpha=2$, which we
used in Figure~\ref{fig:fstar}. Part (b) is stronger when
$p>1/r$, e.g., for the whole space $\W{n}$ with every $n\ge4$, where
$p\ge1/15>1/r$; with $p\le
p^*=|L^-|/(3|L|)$, and since $2x(1-x)$ is increasing for $x\le1/2$, it
gives
\begin{equation}
  S_{\text{cl}}(G_{L-L}(n))\ge1-\min\left\{2p^*,\tfrac{r}{r-1}2p^*(1-p^*)\right\},
  \label{eq:sym-asym-bodor}
\end{equation}
$r=4^{n-1}-1$, and a correspondingly improved lower bound
$F^{**}(G_{L-L}(n))\ge F^*(G_{L-L}(n))$ on the critical fidelity of the
line--line game (Table~\ref{tab:practical}). As $p^*\to1/6$, the limit
$L_2=1/3$ of Proposition~\ref{prop:error} improves to $4/9$. For the
three-qubit configurations of Table~\ref{tab:kvantum_eredmenyek_szimmetrikus},
the minimum in Eq.~\eqref{eq:sym-asym} is attained by (a).

As the quantum winning probabilities of the two games are equal
(Proposition~\ref{prop:SQ}), a lower classical value means a lower
critical fidelity: for two qubits, where both classical values are
known, the line--line game tolerates more noise ($0.866$ instead of
$0.935$ for the doily). Whether this persists for $n\ge3$ depends on the
classical values of the line--line games, which are not known.

\section{Discussion}
\label{sec:discussion}

We have considered pseudo-telepathy games built on commuting Pauli
observables from single small configurations to two families of games
defined for any number of qubits, and studied how well their quantum
advantage survives when the shared entangled pairs are noisy. The
advantage requires the fidelity of the whole shared state to stay
above a constant, so it becomes harder to observe as more qubits are
used, and in the line--point version the doily is already essentially
as robust as any game on all observables of more qubits. At the same
time, noise acting independently on the qubit pairs generate a
difference in quantum winning probabilities for games with the same
classical winning probability. This points to the possibility of a
classification of these games finer than the classical one.

On the classical side, the best classical winning probability of the
line--point version on all observables is not known beyond three qubits, and neither is it for the
four-qubit elliptic quadrics. Our integer program certifies the known
three-qubit values, but for four qubits its certified bounds are still
weaker than the known ones. Adding constraints from
the doilies contained in the configuration, which are known to be
valid, could make it competitive and narrow the interval that locates
the critical fidelity. For the line--line version, classical values are
known only for the smallest configurations; knowing them would fix its
critical fidelity, for which only lower bounds are available at
present, and decide whether this
version remains more robust than the line--point one for more qubits.

On the quantum side, our critical fidelities refer to the standard
strategy, identical Werner states and perfect measurements. Whether
other strategies, such as the use of specially tailored generalized
measurements, can lower them with the same noisy resource is open, and
so is the effect of other noise models, of general two-qubit states,
of pairs with different fidelities, and of imperfect measurements. We
have shown that the critical fidelity of the line--point version tends
to one and that on all observables of three or more qubits it is not
noticeably below that of the doily, but not that it increases monotonically with the number of
qubits. Finally, since the noise distinguishes classically equivalent
configurations, it is natural to ask which set of observables is the
most robust for a given number of qubits and a given noise; this is
also the question an experiment faces when choosing a game.

\begin{table*}[htbp]
  \centering
  \caption{Classes of quadrics of $\W{n}$ by the number $j$ of $Y$'s in
    the seed (hyp.: hyperbolic, ell.: elliptic), with representative
    seeds and the number of seeds in the class, the numbers $N_k$ of
    points with $k$ non-identity factors, the Werner polynomials $S_Q(F)$
    of the corresponding games, and the critical fidelities $\tilde F$ of
    the line--point games.}
  \label{tab:app-werner}
  \footnotesize
  \setlength{\tabcolsep}{4pt}
  \begin{tabular}{@{}cccl rrrr lc@{}}
    \toprule
    $n$ & Type & $j$ & Seeds & $N_1$ & $N_2$ & $N_3$ & $N_4$ & $S_Q(F)$ & $\tilde F$ \\
    \midrule
    2 & hyp. & 0 & $II$ (9) & 4 & 5 & & & $\frac{1}{81}\left(40F^2+4F+37\right)$ & $0.945$ \\[2pt]
    2 & hyp. & 2 & $YY$ (1) & 0 & 9 & & & $\frac{1}{9}\left(8F^2-4F+5\right)$ & $0.957$ \\[2pt]
    2 & ell. & 1 & $IY$ (6) & 2 & 3 & & & no lines & --- \\[2pt]
    \midrule
    3 & hyp. & 0 & $III$ (27) & 6 & 15 & 14 & & $\frac{1}{945}\left(448F^3+24F^2+12F+461\right)$ & $0.953$ \\[2pt]
    3 & hyp. & 2 & $IYY$ (9) & 2 & 15 & 18 & & $\frac{1}{105}\left(64F^3-8F^2-4F+53\right)$ & $0.957$ \\[2pt]
    3 & ell. & 1 & $IIY$ (27) & 4 & 11 & 12 & & $\frac{1}{243}\left(128F^3-8F^2+4F+119\right)$ & $0.954$ \\[2pt]
    3 & ell. & 3 & $YYY$ (1) & 0 & 27 & 0 & & $\frac{1}{9}\left(8F^2-4F+5\right)$ & $0.948$ \\[2pt]
    \midrule
    4 & hyp. & 0 & $IIII$ (81) & 8 & 30 & 56 & 41
      & $\frac{1}{10935}\left(5248F^4+128F^3+96F^2+32F+5431\right)$ & $0.964$ \\[2pt]
    4 & hyp. & 2 & $IIYY$ (54) & 4 & 26 & 60 & 45
      & $\frac{1}{1215}\left(640F^4-32F^2+607\right)$ & $0.966$ \\[2pt]
    4 & hyp. & 4 & $YYYY$ (1) & 0 & 54 & 0 & 81
      & $\frac{1}{135}\left(128F^4-128F^3+96F^2-32F+71\right)$ & $0.967$ \\[2pt]
    \midrule
    4 & ell. & 1 & $IIIY$ (108) & 6 & 24 & 50 & 39
      & $\frac{1}{3213}\left(1664F^4-64F^3+16F+1597\right)$ &  $0.947 \leqslant \tilde F \leqslant 0.966$ \\[2pt]
    4 & ell. & 3 & $IYYY$ (12) & 2 & 36 & 54 & 27
      & $\frac{1}{357}\left(128F^4+64F^3-16F+181\right)$ & $0.945 \leqslant \tilde F \leqslant 0.964$ \\
    \bottomrule
  \end{tabular}
\end{table*}

\section*{Data availability}
The research data of the MILP computations of
Section~\ref{sec:methods-milp}, i.e., the MILP generator and run
scripts, the generated models, the solver outputs and solutions, and a
script that independently verifies the models and solutions, are
available in the Git repository
\url{https://gitlab.wigner.hu/koniorczyk.matyas/doily_milp}.

\section*{Acknowledgements}
Computational resources were provided by the Wigner Scientific Computing
Laboratory (WSCLAB) at the HUN-REN Wigner Research Centre for Physics.
We thank the developers of the SCIP Optimization
Suite~\cite{Hojny2025scip}, which we used for the MILP computations.
We thank Andr\'as Frigyik for reviewing the manuscript.

G.H. and A.B. were supported by the 2021 Thematic Excellence Programme
of the NKFIH (Project No. TKP2021-NVA-04).

\section*{Author contributions}
A.B.: research idea, game structure proposal, and calculations.
G.H.: calculations
P.N.: 0-1 programming approach and its
implementation. M.K.: conceptualization, discussion, integration,
supervision, and manuscript preparation.

During the preparation of this work the authors used Claude
(Anthropic) for language editing, literature search, and
verifications. The research ideas belong to the authors, and Claude
was used as an assistant under human supervision.  The authors
reviewed and edited all output and take full responsibility for the
content of the publication.

\appendix

\section{Werner polynomials of the quadrics}
\label{App:werner}

By Theorem~\ref{thm:werner}, the Werner polynomial of a game on a
quadric, i.e., its quantum winning probability with Werner states as a
function of $F$, depends only on the numbers $N_k$ of its points with
$k$ non-identity factors. By Proposition~\ref{prop:Nk}, these numbers
depend only on the number $j$ of $Y$'s in the seed, and
Corollary~\ref{cor:quadricSQ} gives the polynomial in closed form.
Table~\ref{tab:app-werner} lists the classes for $n=2,3,4$,
with the numbers $N_k$, the Werner
polynomials, and the critical fidelities of the line--point games (bounds
for $n=4$ elliptic quadrics). For
these configurations the contextuality degree is
known~\cite{deBoutray2022jpa,Li2026arxiv} (except for the $n=4$ elliptic quadrics). We have also checked the
classes by enumerating all seeds.

For $n=2$, the hyperbolic class $j=0$ contains the usual magic square
(seed $II$) and 8 other configurations; for these we recover the Werner
polynomial of the Mermin--Peres game of~\cite{Homa2026jpa}. For
example, the quadric with seed $II$ consists of the nine words with no
or two $Y$ factors: $IX$, $IZ$, $XI$, $ZI$ and $XX$, $XZ$, $ZX$, $ZZ$,
$YY$. The seed
$YY$ gives a magic square all of whose words have two non-identity
factors. Its polynomial was not known to us when
writing~\cite{Homa2026jpa}, and it gives a smaller quantum advantage. The
two-qubit elliptic quadrics consist of five pairwise anticommuting
words, so they contain no lines and do not define a game. For $n=3$, the
elliptic quadric with seed $YYY$ consists of words of weight two only.
The coefficient of $F^3$ in its polynomial vanishes, and the polynomial is
the same as for the seed $YY$ of two qubits (see the remark after
Corollary~\ref{cor:quadricSQ}). For $n=4$, the hyperbolic quadrics have
$135$ points and $1575$ lines, and their contextuality degree is
$315$~\cite{Li2026arxiv}, so the classical value of the line--point game
is $14/15$. The elliptic quadrics  have
$119$ points and $1071$ lines, and their contextuality degree is
between $215$ and $315$, so the classical value of the line--point game
is between $46/51\approx 0.9019$ and $2998/3213\approx 0.9331$.

\clearpage
%\bibliographystyle{quantum}
%\bibliography{SuperDoily}

\begin{thebibliography}{10}

\bibitem{KochenSpecker1967}
Simon Kochen and Ernst~P. Specker.
\newblock ``The problem of hidden variables in quantum mechanics''.
\newblock Journal of Mathematics and Mechanics {\bf 17}, 59--87~(1967).

\bibitem{Bell1966rmp}
John~S. Bell.
\newblock ``On the problem of hidden variables in quantum mechanics''.
\newblock \href{https://dx.doi.org/10.1103/RevModPhys.38.447}{Reviews of Modern
  Physics {\bf 38}, 447--452}~(1966).

\bibitem{Bell1964}
John~S. Bell.
\newblock ``On the {Einstein} {Podolsky} {Rosen} paradox''.
\newblock \href{https://dx.doi.org/10.1103/PhysicsPhysiqueFizika.1.195}{Physics
  Physique Fizika {\bf 1}, 195--200}~(1964).

\bibitem{Clauser1969prl}
John~F. Clauser, Michael~A. Horne, Abner Shimony, and Richard~A. Holt.
\newblock ``Proposed experiment to test local hidden-variable theories''.
\newblock \href{https://dx.doi.org/10.1103/PhysRevLett.23.880}{Physical Review
  Letters {\bf 23}, 880--884}~(1969).

\bibitem{Brunner2014rmp}
Nicolas Brunner, Daniel Cavalcanti, Stefano Pironio, Valerio Scarani, and
  Stephanie Wehner.
\newblock ``Bell nonlocality''.
\newblock \href{https://dx.doi.org/10.1103/RevModPhys.86.419}{Reviews of Modern
  Physics {\bf 86}, 419--478}~(2014).

\bibitem{Cleve2004ccc}
Richard Cleve, Peter H{\o}yer, Benjamin Toner, and John Watrous.
\newblock ``Consequences and limits of nonlocal strategies''.
\newblock In Proceedings of the 19th IEEE Annual Conference on Computational
  Complexity (CCC 2004).
\newblock \href{https://dx.doi.org/10.1109/CCC.2004.1313847}{Pages 236--249}.
\newblock ~(2004).
\newblock
  \href{http://arxiv.org/abs/quant-ph/0404076}{arXiv:quant-ph/0404076}.

\bibitem{Peres1990pla}
Asher Peres.
\newblock ``Incompatible results of quantum measurements''.
\newblock \href{https://dx.doi.org/10.1016/0375-9601(90)90172-K}{Physics
  Letters A {\bf 151}, 107--108}~(1990).

\bibitem{Mermin1990prl}
N.~David Mermin.
\newblock ``Simple unified form for the major no-hidden-variables theorems''.
\newblock \href{https://dx.doi.org/10.1103/PhysRevLett.65.3373}{Physical Review
  Letters {\bf 65}, 3373--3376}~(1990).

\bibitem{Aravind2002fpl}
P.~K. Aravind.
\newblock ``Bell's theorem without inequalities and only two distant
  observers''.
\newblock \href{https://dx.doi.org/10.1023/A:1021272729475}{Foundations of
  Physics Letters {\bf 15}, 397--405}~(2002).

\bibitem{Brassard2005fp}
Gilles Brassard, Anne Broadbent, and Alain Tapp.
\newblock ``Quantum pseudo-telepathy''.
\newblock \href{https://dx.doi.org/10.1007/s10701-005-7353-4}{Foundations of
  Physics {\bf 35}, 1877--1907}~(2005).

\bibitem{Saniga2007astp}
Metod Saniga and Michel Planat.
\newblock ``Multiple qubits as symplectic polar spaces of order two''.
\newblock Advanced Studies in Theoretical Physics {\bf 1}, 1--4~(2007).

\bibitem{Saniga2007sigma}
Metod Saniga, Michel Planat, Petr Pracna, and Hans Havlicek.
\newblock ``The {Veldkamp} space of two-qubits''.
\newblock \href{https://dx.doi.org/10.3842/SIGMA.2007.075}{SIGMA {\bf 3},
  075}~(2007).

\bibitem{deBoutray2022jpa}
Henri de~Boutray, Fr{\'e}d{\'e}ric Holweck, Alain Giorgetti, Pierre-Alain
  Masson, and Metod Saniga.
\newblock ``Contextuality degree of quadrics in multi-qubit symplectic polar
  spaces''.
\newblock \href{https://dx.doi.org/10.1088/1751-8121/aca36f}{Journal of Physics
  A: Mathematical and Theoretical {\bf 55}, 475301}~(2022).

\bibitem{Arkhipov2012}
Alex Arkhipov.
\newblock ``Extending and characterizing quantum magic games''~(2012).
\newblock  \href{http://arxiv.org/abs/1209.3819}{arXiv:1209.3819}.

\bibitem{Kelleher2024jpa}
Colm Kelleher, Fr{\'e}d{\'e}ric Holweck, and P{\'e}ter L{\'e}vay.
\newblock ``Exploiting finite geometries for better quantum advantages in
  {Mermin}-like games''.
\newblock \href{https://dx.doi.org/10.1088/1751-8121/ad4d2d}{Journal of Physics
  A: Mathematical and Theoretical {\bf 57}, 245303}~(2024).

\bibitem{Muller2024mscs}
Axel Muller, Metod Saniga, Alain Giorgetti, Henri de~Boutray, and
  Fr{\'e}d{\'e}ric Holweck.
\newblock ``New and improved bounds on the contextuality degree of multi-qubit
  configurations''.
\newblock \href{https://dx.doi.org/10.1017/S0960129524000057}{Mathematical
  Structures in Computer Science {\bf 34}, 322--343}~(2024).

\bibitem{Saniga2025quantum}
Metod Saniga, Fr{\'e}d{\'e}ric Holweck, Colm Kelleher, Axel Muller, Alain
  Giorgetti, and Henri de~Boutray.
\newblock ``Hexagons govern three-qubit contextuality''.
\newblock Quantum {\bf 9}, 1601~(2025).
\newblock  \href{http://arxiv.org/abs/2312.07738}{arXiv:2312.07738}.

\bibitem{Li2026arxiv}
Zhengyu Li, Amandeep Gupta, and Vijay Ganesh.
\newblock ``The four-qubit hyperbolic quadric has contextuality degree
  315''~(2026).
\newblock  \href{http://arxiv.org/abs/2610.26465}{arXiv:2610.26465}.

\bibitem{Muller2025jpa}
Axel Muller, Metod Saniga, Alain Giorgetti, Fr{\'e}d{\'e}ric Holweck, and Colm
  Kelleher.
\newblock ``A new heuristic approach for contextuality degree estimates and its
  four- to six-qubit portrayals''.
\newblock \href{https://dx.doi.org/10.1088/1751-8121/add22b}{Journal of Physics
  A: Mathematical and Theoretical {\bf 58}, 215302}~(2025).

\bibitem{Homa2026jpa}
G{\'a}bor Homa, Andr{\'a}s Bodor, and J{\'o}zsef~Zsolt Bern{\'a}d.
\newblock ``Quantitative comparison of quantum pseudo-telepathy games and
  {Bell} inequalities''.
\newblock \href{https://dx.doi.org/10.1088/1751-8121/ae3e45}{Journal of Physics
  A: Mathematical and Theoretical {\bf 59}, 065305}~(2026).

\bibitem{Gottesman1998group22}
Daniel Gottesman.
\newblock ``The {Heisenberg} representation of quantum computers''.
\newblock In S.~P. Corney, R.~Delbourgo, and P.~D. Jarvis, editors, Group22:
  Proceedings of the XXII International Colloquium on Group Theoretical Methods
  in Physics.
\newblock Pages 32--43.
\newblock Cambridge, MA~(1999). International Press.
\newblock
  \href{http://arxiv.org/abs/quant-ph/9807006}{arXiv:quant-ph/9807006}.

\bibitem{Polster2001mi}
Burkard Polster, Andreas~E. Schroth, and Hendrik Van~Maldeghem.
\newblock ``Generalized flatland''.
\newblock \href{https://dx.doi.org/10.1007/BF03024601}{The Mathematical
  Intelligencer {\bf 23}, 33--47}~(2001).

\bibitem{Calderbank1998ieee}
A.~Robert Calderbank, Eric~M. Rains, Peter~W. Shor, and Neil J.~A. Sloane.
\newblock ``Quantum error correction via codes over {GF(4)}''.
\newblock \href{https://dx.doi.org/10.1109/18.681315}{IEEE Transactions on
  Information Theory {\bf 44}, 1369--1387}~(1998).
\newblock
  \href{http://arxiv.org/abs/quant-ph/9608006}{arXiv:quant-ph/9608006}.

\bibitem{Dehaene2003pra}
Jeroen Dehaene and Bart De~Moor.
\newblock ``Clifford group, stabilizer states, and linear and quadratic
  operations over {GF(2)}''.
\newblock \href{https://dx.doi.org/10.1103/PhysRevA.68.042318}{Physical Review
  A {\bf 68}, 042318}~(2003).
\newblock
  \href{http://arxiv.org/abs/quant-ph/0304125}{arXiv:quant-ph/0304125}.

\bibitem{Cleve2014icalp}
Richard Cleve and Rajat Mittal.
\newblock ``Characterization of binary constraint system games''.
\newblock In Automata, Languages, and Programming (ICALP 2014).
\newblock \href{https://dx.doi.org/10.1007/978-3-662-43948-7_27}{Volume 8572 of
  Lecture Notes in Computer Science, pages 320--331}.
\newblock Springer~(2014).
\newblock  \href{http://arxiv.org/abs/1209.2729}{arXiv:1209.2729}.

\bibitem{Hanyecz2025cryptography}
Ott{\'o} Hanyecz, Andr{\'a}s Bodor, Peter Adam, and M{\'a}ty{\'a}s Koniorczyk.
\newblock ``{Bell--Clauser--Horne--Shimony--Holt} behavior under quantum loss
  and decoherence''.
\newblock \href{https://dx.doi.org/10.3390/cryptography9020025}{Cryptography
  {\bf 9}, 25}~(2025).

\bibitem{Werner1989pra}
Reinhard~F. Werner.
\newblock ``Quantum states with {Einstein-Podolsky-Rosen} correlations
  admitting a hidden-variable model''.
\newblock \href{https://dx.doi.org/10.1103/PhysRevA.40.4277}{Physical Review A
  {\bf 40}, 4277--4281}~(1989).

\bibitem{HorodeckiMPR1996pla}
Micha{\l} Horodecki, Pawe{\l} Horodecki, and Ryszard Horodecki.
\newblock ``Separability of mixed states: necessary and sufficient
  conditions''.
\newblock \href{https://dx.doi.org/10.1016/S0375-9601(96)00706-2}{Physics
  Letters A {\bf 223}, 1--8}~(1996).

\bibitem{Hastad2001jacm}
Johan H{\aa}stad.
\newblock ``Some optimal inapproximability results''.
\newblock \href{https://dx.doi.org/10.1145/502090.502098}{Journal of the ACM
  {\bf 48}, 798--859}~(2001).

\bibitem{Hojny2025scip}
Christopher Hojny, Mathieu Besan{\c{c}}on, Ksenia Bestuzheva, Sander Borst,
  Antonia Chmiela, Jo{\~{a}}o Dion{\'{i}}sio, Leon Eifler, Mohammed Ghannam,
  Ambros Gleixner, Adrian G{\"{o}}{\ss}, Alexander Hoen, Rolf van~der Hulst,
  Dominik Kamp, Thorsten Koch, Kevin Kofler, Jurgen Lentz, Stephen~J. Maher,
  Gioni Mexi, Erik M{\"{u}}hmer, Marc~E. Pfetsch, Sebastian Pokutta, Felipe
  Serrano, Yuji Shinano, Mark Turner, Stefan Vigerske, Matthias Walter, Dieter
  Weninger, and Liding Xu.
\newblock ``{The SCIP Optimization Suite 10.0}''.
\newblock Technical report.
\newblock Optimization Online~(2025).
\newblock
  url:~\url{https://optimization-online.org/2025/11/the-scip-optimization-suite-10-0/}.

\end{thebibliography}

\end{document}